\documentclass[11pt,a4paper]{article}

\newcommand{\abs}[1]{\left|#1\right|}  
\newcommand{\norm}[1]{\left\lVert#1\right\rVert}

\newcommand{\coint}[2]{\left[#1,#2\right)}
\newcommand{\nats}{\mathbb{N}}
\newcommand{\reals}{\mathbb{R}}

\newcommand{\ovec}[1]{\mathbf{#1}}
\newcommand{\omat}[1]{\mathbf{#1}}

\newcommand{\comm}[2]{\stackrel{\pi,\left[#1,#2\right)}{\Longrightarrow}}
\newcommand{\infcomm}[4]{{#1} \comm{#3}{#4} {#2}}
\newcommand{\infcommeps}[5]{{#1} \overset{\pi,\coint{#3}{#4}}{\underset{#5}{\Longrightarrow}} {#2}}
\newcommand{\broadag}[4]{B_{#3}^{#4,\coint{#1}{#2}}}
\newcommand{\timepart}[3]{#1 = \left\{#2_{#3}\right\}_{#3 \in \nats}}
\newcommand{\matinf}[2]{\omat{\Lambda}^{\coint{#1}{#2}}}
\newcommand{\genset}[2]{#1^{#2}}

\newcommand{\norminf}[1]{\norm{#1}_{\infty}}

\newcommand{\sophia}[1]{\!}
\newcommand{\juan}[1]{\!}
\newcommand{\jose}[1]{\!}
\newcommand{\sophiadone}[1]{\!}
\newcommand{\juandone}[1]{\!}
\newcommand{\josedone}[1]{\!}
\newcommand{\addthis}[1]{\!}
\newcommand{\update}[1]{\!}

\newcommand{\GraphSeq}{G}

\newcommand{\GraphSet}{\mathcal{G}_N}

\usepackage[margin=2.5cm]{geometry}
\usepackage[utf8]{inputenc}
\usepackage[T1]{fontenc}
\usepackage{lmodern}
\usepackage{microtype}

\usepackage{amsmath}
\usepackage{amssymb}
\usepackage{amsthm}

\usepackage{authblk}

\usepackage{xcolor}

\definecolor{darkblue1}{rgb}{0, 0, 1.0}
\definecolor{darkred1}{rgb}{1.0, 0.01, 0.15}

\definecolor{blue1}{rgb}{0.2, 0.4, 0.8}
\definecolor{blue2}{rgb}{0.4, 0.6, 0.9}
\definecolor{blue3}{rgb}{0.6, 0.7, 1.0}

\definecolor{red1}{rgb}{0.9, 0.2, 0.2}
\definecolor{red2}{rgb}{0.8, 0.4, 0.4}
\definecolor{red3}{rgb}{1.0, 0.6, 0.6}

\definecolor{purple1}{rgb}{0.6, 0.2, 0.8}
\definecolor{purple2}{rgb}{0.7, 0.4, 0.9}
\definecolor{purple3}{rgb}{0.8, 0.6, 1.0}

\definecolor{green1}{rgb}{0.01, 1.0, 0.02}
\definecolor{green2}{rgb}{0.4, 0.9, 0.4}
\definecolor{green3}{rgb}{0.6, 1.0, 0.6}

\usepackage{graphicx}
\usepackage{subcaption}
\usepackage{booktabs}

\usepackage{tikz}

\usetikzlibrary{
    arrows.meta,
    decorations.markings,
    positioning,
    automata,
    graphs,
    quotes,
    fit
}

\usepackage{pgfplots}
\pgfplotsset{compat=1.18}

\usepackage{listings}
\usepackage[disable]{todonotes}

\usepackage[numbers,sort&compress]{natbib}

\usepackage[
    colorlinks=true,
    linkcolor=blue1,
    citecolor=blue1,
    urlcolor=blue1
]{hyperref}

\providecommand{\Description}[1]{}

\theoremstyle{plain}
\newtheorem{theorem}{Theorem}[section]
\newtheorem{lemma}[theorem]{Lemma}
\newtheorem{corollary}[theorem]{Corollary}
\newtheorem{proposition}[theorem]{Proposition}

\theoremstyle{definition}
\newtheorem{definition}[theorem]{Definition}
\newtheorem{example}[theorem]{Example}

\theoremstyle{remark}
\newtheorem{remark}{Remark}

\title{Consensus via Generating Sets in Multi-Agent
Opinion Dynamics under Changing Influence,
Bias, and Partial Synchrony}

\author[1]{Juan Paz}
\author[2]{Sophia Knight}
\author[1]{Carlos Ramírez}
\author[1]{Camilo Rocha}
\author[3]{Frank Valencia}

\affil[1]{Pontificia Universidad Javeriana Cali, Colombia\\
    \texttt{juanpaz17052000@javerianacali.edu.co}\\
    \texttt{carlosalbertoramirez@javerianacali.edu.co}\\
    \texttt{camilo.rocha@javerianacali.edu.co}}

\affil[2]{Department of Computer Science,
    University of Minnesota Duluth, USA\\
    \texttt{sknight@d.umn.edu}}

\affil[3]{CNRS-LIX, École Polytechnique, France\\
    \texttt{frank.valencia@lix.polytechnique.fr}}

\date{}

\newcommand{\BibTeX}{\rm B\kern-.05em{\sc i\kern-.025em b}\kern-.08em\TeX}

\begin{document}

\maketitle

\begin{abstract}
Consensus is a central property in multi-agent models of opinion
dynamics, capturing whether a population converges to a common value
through repeated interactions. We study it under influence that
changes over time, using \emph{Graph-labeled Opinion Transition
Systems} (GOTS): a run of a GOTS is an infinite sequence of
transitions, each labelled with an influence graph specifying which
agents influence which others at that step, and with what strength. We
focus on \emph{averaging-based GOTS} (AGOTS), where each agent's
opinion is updated as a weighted average of its neighbours'
opinions.

\emph{Schedulers}, which generate the influence graph at each
step, define the classical settings as classes of runs:
synchronous DeGroot dynamics, gossip protocols, partially
synchronous interaction, and confirmation-bias dynamics, as well
as their combinations.

We introduce \emph{$\epsilon$-bounded influence} to quantify
whether indirect interactions retain uniformly positive cumulative
strength over successive finite time intervals along a run.

With it, our main theorem reduces consensus of the whole population to
that of a \emph{generating set}: a set of agents, possibly
influenced from outside, whose cumulative influence covers the
network. All agents reach consensus if and only if the generators
do, with geometric decay of the others' disagreement once the
generators are close to agreement. This covers networks in which no
single agent reaches the whole population and the influences alone
do not force agreement. As a corollary, we extend the classical
characterization of consensus via source strongly connected
components to time-varying influence weights.

As a by-product, the same notion gives a network-level form of
classical weak ergodicity: persistent $\epsilon$-bounded
influence from at least one, possibly changing, agent to every agent
suffices for consensus. From it we recover classical consensus
results for DeGroot dynamics, gossip protocols under $m$-bounded
fairness, and confirmation-bias models, via intermediate theorems
that generalize their settings, and extend the last to fair
partial synchrony.
\end{abstract}


\section{Introduction}
\label{sec.intro}

When does a population of interacting agents converge to consensus? 
In small deliberative groups, such as city councils and juries, unanimous agreement is often attainable; in large digital social networks, it is not. The question of when consensus is guaranteed is of both theoretical and practical interest, and requires understanding how influence propagates and evolves over time in a network.

This paper establishes general conditions under which consensus
is guaranteed, by proposing a transition-system-based framework
for opinion dynamics: \emph{Graph-labeled Opinion Transition
Systems} (GOTS), in the spirit of labelled transition systems
from concurrency theory.

The behaviour of a GOTS is captured by its \emph{runs}: infinite
sequences of transitions labelled with influence graphs, which specify
which agents influence which others at each step, and with what
strength. We focus on \emph{averaging-based GOTS} (AGOTS), where the
opinion of each agent is updated as a weighted average of the opinions
of its neighbours. This
mechanism is empirically supported by social-science
studies~\cite{degrootEmpirico2015,Chandrasekhar2020,Moussaid2013}
and, combined with dynamically changing influence graphs,
recovers more elaborate update rules such as those induced by
cognitive biases.
Indeed, by using appropriate \emph{schedulers}, which generate
the influence graph at each step from the current state and time, AGOTS
recovers classical DeGroot
dynamics~\cite{Degroot1974,berger1981}, gossip
protocols~\cite{Fagnani2008,aranda2026fairness}, partially
synchronous interaction (Section~\ref{sec.model.ps}), and confirmation-bias
dynamics~\cite{Alvim2023,alvim-multiagentopinion-forte2024}.
A single run of an AGOTS is a sequence of
row-stochastic averaging steps, and schedulers add no expressive
power at that level. Their role is to define \emph{classes} of runs: each
model above is the set of runs generated by a class of
schedulers, and combinations, say partially synchronous interaction
under confirmation bias (Corollary~\ref{cor.consensus.bias}), are
classes in the same sense. Consensus
conditions can then be stated once and discharged uniformly
across models that previously required separate arguments, and
run properties such as fairness become expressible.
Bounded-confidence models~\cite{deffuant2000,rainer2002} are
likewise expressible via state-dependent schedulers, though their
threshold dynamics need not satisfy our consensus conditions
(Section~\ref{sec.relatedworks}).

A run \emph{converges to consensus} if all agents' opinions tend
to a common value. To establish our main result, we introduce a
quantitative tool, \emph{$\epsilon$-bounded influence}, which
measures whether
indirect interactions retain uniformly positive cumulative strength
over the successive finite intervals of some time partition (their lengths
need not be uniformly bounded); its absence,
\emph{fading influence}, captures settings where information
reaches every agent but accumulated strength has no positive lower bound.

Our main result (Theorem~\ref{thm.consensus.agreement}) reduces
consensus of a population to that of a witness set:
if a subset of agents (a \emph{generating set}) collectively
covers the network with $\epsilon$-bounded influence on each interval, then all
agents reach consensus if and only if the generators do. It
applies in fragmented or hierarchical settings where
no single agent has global reach. Unlike the source strongly connected
components of the classical theory, generators may
themselves receive influence from outside the set. It also applies
when consensus depends on the initial opinions
(Example~\ref{ex:genset}), whereas conditions ensuring weak
ergodicity force consensus from every initial state. The proof is a
direct contraction argument rather than an ergodicity argument,
and yields geometric decay of the non-generators' disagreement
once the generators are close to agreement. As a corollary, the
theorem extends the classical characterization of consensus
via source strongly connected
components~\cite{Degroot1974,berger1981,golub2017} to
time-varying influence weights.

As a by-product, $\epsilon$-bounded influence yields a second result
(Theorem~\ref{thm.consensus.concepsbroad}), which guarantees consensus
when, on each interval of some time
partition, the cumulative influence of some agent, an
\emph{$\epsilon$-broadcast agent} on that interval, reaches every
agent with strength bounded below by a fixed $\epsilon>0$. The
theorem is classical in content: its condition is equivalent to
\emph{weak ergodicity} of the underlying non-homogeneous Markov
chain, and the proof is based on Hajnal's criterion~\cite{Hajnal1958}. The
contribution is the form of the condition, a network-level witness
stated in terms of cumulative influence along time-ordered paths
in the influence graphs, which a scheduler class can be shown to
guarantee by construction. Its hypotheses avoid assumptions made, in
various combinations, in the consensus literature on switching
topologies~\cite{jadbabaie2003,ren2005,moreau2005,cao2008,touri2014}
and cut-balanced interactions~\cite{hendrickx2013}:
self-loops, reciprocity, and bounded interval lengths.
As corollaries we recover the classical DeGroot consensus
theorem~\cite{Degroot1974,berger1981} for strongly connected
aperiodic graphs, the $m$-bounded fairness consensus
of~\cite{aranda-fariness-concur2024} for gossip protocols, and
the confirmation-bias case, with self-loops, of the consensus theorem
of~\cite{alvim-multiagentopinion-forte2024}, which we
extend to fair partial synchrony (Corollary~\ref{cor.consensus.bias}).

The framework also supports statements that quantify over classes
of runs. Fairness illustrates this: the $m$-bounded fairness
consensus of~\cite{aranda-fariness-concur2024} follows
uniformly as a corollary of the recurrent-broadcast theorem
(Theorem~\ref{thm.consensus.convbouint}), whose hypothesis is not
tied to gossip communication, and $\epsilon$-bounded influence
isolates the mechanism behind the known failure of strong
fairness~\cite{aranda-fariness-concur2024}:
Remark~\ref{rem:counter-example} exhibits a strongly fair run on
a strongly connected graph whose influence fades, and which
provably does not converge to consensus.

\paragraph{Contributions.} In summary: (i)~our main result, the
generating-set theorem (Theorem~\ref{thm.consensus.agreement}), based on
$\epsilon$-bounded influence, reducing
consensus of a population to consensus of a generating set, with a
corollary extending the source-SCC characterization to
time-varying weights; (ii)~as a by-product, the
broadcast theorem
(Theorem~\ref{thm.consensus.concepsbroad}), whose hypothesis, a network-level witness
equivalent to classical weak ergodicity, dispenses with self-loops,
per-step weight floors, bounded interval lengths, and reciprocity; (iii)~the
GOTS/AGOTS framework, in which synchronous, asynchronous,
partially synchronous, and bias-induced models and their
combinations are classes of runs, and the classical consensus
results above follow uniformly as corollaries; (iv)~fairness
reexamined through $\epsilon$-bounded influence: the $m$-bounded
fairness consensus of~\cite{aranda-fariness-concur2024} as a corollary
of recurrent broadcast, and the known failure of strong
fairness~\cite{aranda-fariness-concur2024} traced to fading influence.

This work builds on several lines of research on opinion dynamics
with gossip-like communication, heterogeneous update
mechanisms, and bias
effects~\cite{Alvim2023,aranda-fariness-concur2024,boyd-gossip:tit2006,deffuant2000,Fagnani2008,paz-genbias-cna2025,rainer2002,alvim-multiagentopinion-forte2024,aranda-biases-eumas2026},
combining these aspects with dynamic influence in a
single formal model.

The standard tools used in our proofs (stochastic matrices, the
scrambling coefficient, weak ergodicity) are recalled in
Appendix~\ref{sec.prelimapp}. The proof of our main
theorem is given in the body; the remaining proofs are in
Appendix~\ref{sec.proofs}.
For reproducibility, the repository \url{https://github.com/calrare704/brains-general-model} 
also contains a Python implementation of Example~\ref{ex:genset}, 
which illustrates our main theorem; it reproduces the two runs of
Fig.~\ref{fig.genset-evolution} and simulates the example from any
initial opinions.

\section{The Model}
\label{sec.model}

Two classical models of opinion dynamics occupy opposite extremes of
the communication spectrum. In the DeGroot
model~\cite{berger1981,Degroot1974,golub2017}, all agents update
simultaneously over a fixed influence graph (fully synchronous). In
gossip
protocols~\cite{aranda-fariness-concur2024,boyd-gossip:tit2006,Fagnani2008,Wang2022},
a single pair of agents interacts at each step (fully
asynchronous\footnote{In the opinion-dynamics
sense~\cite{Degroot1974,boyd-gossip:tit2006,Fagnani2008}, related
to but distinct from the distributed-systems sense of no timing
assumptions on message delivery or process speeds.}).
In their basic forms, both assume a fixed underlying influence graph
with time-invariant weights: only the communication schedule (which edges are active at
each step) differs between the two.
This section proposes a framework that lifts these restrictions: both
the interaction structure and the influence weights may vary over
time, depend on the current opinion state, or be determined by
external factors. It captures dynamic networks, cognitive biases, and stochastic
interaction patterns within a single transition-system framework, with
DeGroot and gossip dynamics as special cases and partially synchronous
modes in between.

\subsection{Influence Graphs}

\begin{definition}[Influence Graph]\label{def.model.infgraph}
An \emph{influence graph} on $N \in \nats_{>0}$ agents is a triple
$G=(A,E,I)$ with $A=\{1,\ldots,N\}$, $E\subseteq A\times A$, and
$I\colon A\times A\to[0,1]$ such that, for all $a,b\in A$,
$I(b,a)>0 $ iff $(b,a)\in E$, and $\sum_{c\in A} I(c,a)=1$;
$\GraphSet$ is the set of such graphs.
\end{definition}

The relation $(b,a)\in E$ means that agent $b$ influences agent $a$,
and $I(b,a)$, abbreviated to $I_{b,a}$, is the strength of that
influence, from $0$ (no influence) to $1$ (complete influence). The
total influence received by any agent $a$ is normalized to $1$, so
every agent is influenced by at least one agent, possibly herself
($I_{a,a}$ is her \emph{self-influence}). The edge set $E$ is
determined by $I$, but we keep it as a separate component to refer
conveniently to the edge structure of $G$.

\subsection{Opinion Update Models}

As in DeGroot-type models~\cite{berger1981,Degroot1974,golub2017},
agents' opinions concerning a given proposition (e.g., ``the benefits
of AI outweigh its risks'') evolve in discrete time. They are
represented by a vector $\ovec{x}\in[0,1]^N$, called an \emph{opinion
state}, where $\ovec{x}_a$ is the opinion of agent $a$: the values
$0$ and $1$ stand for complete disagreement and complete agreement,
and values in between measure degrees of agreement.

\begin{definition}[Opinion update function]\label{def.model.updfunc}
An \emph{opinion update function} for $N$ agents is a map $\mu_N\colon
\GraphSet\times[0,1]^N\to[0,1]^N$. We write
$\ovec{x}\xrightarrow[\mu_N]{\,G\,}\ovec{y}$ for
$\mu_N(G,\ovec{x})=\ovec{y}$, omitting $\mu_N$ when clear from context.
\end{definition}

In the spirit of transitions in concurrency and automata
theory~\cite{milner-ccs:book}, $\ovec{x}\xrightarrow{\,G\,}\ovec{y}$
reads: the opinion state $\ovec{x}$ evolves into $\ovec{y}$ under the
environment represented by $G$. This leads to a general notion of
opinion transition system and run.

\begin{definition}[GOTS]\label{def.model.opmod}
Let $A=\{1,\ldots,N\}$. An ($N$-agent) \emph{Graph-labeled Opinion
Transition System} (GOTS) is a tuple $M=(\ovec{x}^0,\mu_N)$, where
$\ovec{x}^0\in[0,1]^N$ is the initial opinion state and $\mu_N$ is
an opinion update function for $N$ agents. A \emph{run} of $M$ is an
infinite sequence
$
\pi=\ovec{x}^0\xrightarrow{\,G^0\,}\ovec{x}^1
\xrightarrow{\,G^1\,}\ovec{x}^2
\xrightarrow{\,G^2\,}\cdots
$
such that $\ovec{x}^{t+1}=\mu_N(G^t,\ovec{x}^t)$ for every $t\in\nats$. Here
$\ovec{x}^t$ and $G^t=(A,E^t,I^t)$ are the opinion state and
influence graph at time $t$;
$\GraphSeq(\pi)=\{G^t\}_{t\in\nats}$ is its graph sequence.
\end{definition}

A fundamental question in multi-agent systems and in models of social
learning is that of consensus~\cite{Degroot1974}, i.e., whether the
opinions of the agents converge to a common value; in social settings,
difficulty converging to a consensus may be a sign of polarization.

\begin{definition}[Consensus]\label{def:consensus}
Let $\pi$ be a run of a GOTS $M=(\ovec{x}^0,\mu_N)$. The agents in
$B\subseteq A$ \emph{converge} to an opinion value $v\in[0,1]$ in $\pi$
if $\lim_{t\to\infty}\ovec{x}_b^t=v$ for every $b \in B$, and
\emph{converge to consensus} in $\pi$ if they converge to some opinion
value in $\pi$. The run $\pi$ \emph{converges to consensus} if all
agents in $A$ converge to consensus in $\pi$.
\end{definition}

\subsection{Averaging-based GOTS}

\begin{definition}[AGOTS]\label{def.model.AGOTS}
An $N$-agent GOTS $M=(\ovec{x}^0,\mu_N)$ is an \emph{averaging-based
GOTS}, or simply an \emph{AGOTS}, if, for every influence graph
$G=(A,E,I)\in\GraphSet$, every $\ovec{x}\in[0,1]^N$, and every agent
$a\in A$,
\begin{equation}\label{eq:model.degroot-rule}
\mu_N(G,\ovec{x})_a=\sum_{b\in A} I_{b,a}\cdot \ovec{x}_b.
\end{equation}
\end{definition}

At each step of a run of an AGOTS, the opinion of an agent $a$ is
replaced by a weighted average of the opinions of the agents that
influence $a$ at that stage, possibly including $a$ herself. Since
$\sum_{b\in A} I_{b,a}=1$, the update rule~\eqref{eq:model.degroot-rule}
may equivalently be written as
\begin{equation}\label{eq:model.degroot-disagreement}
\mu_N(G,\ovec{x})_a=\ovec{x}_a+\sum_{b\in A} I_{b,a}\cdot(\ovec{x}_b-\ovec{x}_a),
\end{equation}
i.e., the present opinion of $a$ corrected by a weighted sum of her
disagreements with those who influence her.

Weighted-average opinion formation is consistent with experimental
findings on how individuals update their beliefs in social
networks~\cite{BrandtsGiritligilWeber2015,degrootEmpirico2015,Chandrasekhar2020,Corazzini2012,Moussaid2013}.
The mechanism is also mathematically fruitful. In the classical
DeGroot model the influence graph is fixed, so the evolution is
governed by a homogeneous Markov chain; in an AGOTS the graph may vary
from one stage to the next, and the dynamics are governed by a
non-homogeneous Markov chain. More precisely, if $\pi$ is a run of an
AGOTS with $G^t=(A,E^t,I^t)$, the matrix $\omat{A}^t$ defined by
$(\omat{A}^t)_{a,b}=I^t_{b,a}$ is stochastic and
\begin{equation}\label{eq:matrix-update}
\ovec{x}^{t+1}=\mu_N(G^t,\ovec{x}^t)=\omat{A}^t\ovec{x}^t.
\end{equation}
Thus the dynamics of an AGOTS are given by a non-homogeneous product
of stochastic matrices, connecting the model with the theory of
non-homogeneous Markov chains and their ergodicity~\cite{Hajnal1958}.

The essential point is that the averaging operator is not modified:
richer forms of opinion dynamics are represented by a scheduler,
possibly random, generating influence graphs whose weights may depend on the current
opinion state and on time.

\subsection{Graph Schedulers and Generated Runs}

Since the graph may vary over time, the framework captures
communication modes from fully synchronous
(all agents update at each step) to fully asynchronous (one
agent updates per step, as in gossip
protocols~\cite{boyd-gossip:tit2006,Fagnani2008,aranda-fariness-concur2024}),
with partially synchronous cases in between. To represent these modes
we borrow from concurrency theory the notion of \emph{schedulers} and
the runs they generate.

\begin{definition}[Graph scheduler]\label{def.run}
Let $M=(\ovec{x}^0,\mu_N)$ be an $N$-agent GOTS. A \emph{graph
scheduler} for $N$ agents is a function
$\sigma\colon[0,1]^N\times\nats\to\GraphSet$. The \emph{run generated
by $(\sigma,M)$} is the infinite sequence
$
\pi=\ovec{x}^0\xrightarrow[\mu_N]{\,G^0\,}\ovec{x}^1
\xrightarrow[\mu_N]{\,G^1\,}\ovec{x}^2
\xrightarrow[\mu_N]{\,G^2\,}\cdots
$
such that, for every $t\in\nats$, one has
$G^t=\sigma(\ovec{x}^t,t)$ and
$\ovec{x}^{t+1}=\mu_N(G^t,\ovec{x}^t)$.
\end{definition}

The scheduler plays a role analogous to that of an \emph{adversary} or
\emph{environment}, as in population protocols and distributed
computing~\cite{BlondinEK18,BlondinEH0M20}: it determines, possibly as
a function of the current opinion state, the influence graph at each
step. It \emph{activates} an edge
$(b,a)$ at time $t$ if $(b,a)\in E^t$, where
$\sigma(\ovec{x}^t,t)=(A,E^t,I^t)$.

\begin{remark}[Runs vs.\ scheduler-generated runs]\label{rem:runs-schedulers}
Every run of $M$ is generated by some scheduler: if $\pi$ has graph
sequence $\{G^t\}_{t\in\nats}$, then $\pi$ is generated by
$(\sigma,M)$ where $\sigma(\ovec{x},t)=G^t$. Schedulers thus add no
expressive power at the level of individual runs, and the consensus
theorems of Sections~\ref{sec.consensus}
and~\ref{sec.consensus.broadcast}, stated for arbitrary runs,
are statements about arbitrary sequences of influence graphs. The role
of schedulers is to define \emph{classes} of runs: the DeGroot,
gossip, partially synchronous, and bias models below each arise as the
runs generated by a class of schedulers, and the corollaries in
Section~\ref{sec.consensus.broadcast} quantify over such classes.
\end{remark}

The simplest scheduler is constant, using the same influence graph at
every stage: this is the classical DeGroot model~\cite{Degroot1974}.

\begin{definition}[DeGroot scheduler]\label{def.model.degroot}
Let $G\in\GraphSet$. The \emph{classical DeGroot scheduler} over $G$
is the constant function $\sigma_G^{\mathsf
  D}\colon[0,1]^N\times\nats\to\GraphSet$ given by $\sigma_G^{\mathsf
  D}(\ovec{x},t)=G$. A run of an AGOTS $M$ is a \emph{classical
DeGroot run} over $G$ if it is generated by
$(\sigma_G^{\mathsf D},M)$.
\end{definition}

\subsubsection{Gossip Update}

At the opposite extreme lies the gossip-style asynchronous update
studied, for instance, in~\cite{aranda-fariness-concur2024}: at each
stage, a single non-self edge $(b,a)$ of an underlying influence graph
$G$ is selected, and only agent $a$ updates her opinion, according to
\begin{equation}\label{eq:gossip}
\ovec{x}_a^{t+1}=(1-I_{b,a})\cdot\ovec{x}_a^t+I_{b,a}\cdot\ovec{x}_b^t,
\qquad
\ovec{x}_c^{t+1}=\ovec{x}_c^t \text{ \ for every } c\neq a.
\end{equation}
This dynamics is obtained by restricting the scheduler to produce, at
each step, a graph with exactly one non-self edge.
\begin{definition}[Gossip scheduler and run]\label{def.model.gossip}
Let \(G=(A,E,I)\in\GraphSet\). A \emph{gossip scheduler} over \(G\)
is a graph scheduler \(\sigma^{\mathsf g}\) for \(N\) agents such
that, for every \(\ovec{x}\in[0,1]^N\) and every \(t\in\nats\),
whenever \(\sigma^{\mathsf g}(\ovec{x},t)=(A,E^t,I^t)\), there exist
distinct agents \(a,b\in A\) with
\(I^t(b,a)=I(b,a)>0\), \(I^t(a,a)=1-I(b,a)\),
\(I^t(c,c)=1\) for every \(c\in A\setminus\{a\}\), and all remaining
influences equal to \(0\).
A run of an AGOTS \(M\) is a \emph{gossip run} over \(G\) if it is
generated by \((\sigma^{\mathsf g},M)\) for some gossip scheduler
\(\sigma^{\mathsf g}\) over \(G\).
\end{definition}

\noindent
By construction, $E^t$ contains the activated non-self edge $(b,a)$,
the self-loops $(c,c)$ for $c\in A\setminus\{a\}$, which keep the
other opinions unchanged, and $(a,a)$ when $I(b,a)<1$. Applying
rule~\eqref{eq:model.degroot-rule} to $G^t$ thus recovers
Eq.~\eqref{eq:gossip}:
$\mu_N(G^t,\ovec{x})_a=(1-I_{b,a})\,\ovec{x}_a+I_{b,a}\,\ovec{x}_b$ and
$\mu_N(G^t,\ovec{x})_c=\ovec{x}_c$ for $c\neq a$.
The \emph{activation sequence} of $\sigma^{\mathsf g}$ in a run is the
infinite sequence $e_0\,e_1\,e_2\cdots$ over $E$, where $e_t$ is the
non-self edge activated at time $t$.

\subsubsection{Bias Update}

Schedulers may depend on time, on the opinion state, or on both. The
biased update of~\cite{alvim-multiagentopinion-forte2024} is captured
by a state-dependent scheduler. There, each disagreement
$\ovec{x}_b-\ovec{x}_a$ in Eq.~\eqref{eq:model.degroot-disagreement}
is replaced by a biased disagreement
$\beta_{a,b}(\ovec{x}_b-\ovec{x}_a)$:
\begin{equation}\label{eq:bias}
\ovec{x}_a^{t+1}
=
\ovec{x}_a^t+\sum_{(b,a)\in E,\, b\neq a}
I_{b,a}\cdot \beta_{a,b}(\ovec{x}_b^t-\ovec{x}_a^t).
\end{equation}
\begin{definition}[Family of receptive-resistant bias functions]
\label{def:rr-bias-family}
Let $G=(A,E,I)\in\GraphSet$. A \emph{family of receptive-resistant
bias functions} for $G$ is a family
$\beta=\{\beta_{a,b}\}_{(b,a)\in E,\; b\neq a}$ of continuous functions
from $[-1,1]$ to $[-1,1]$ with
$\beta_{a,b}(0)=0$ and $0<\beta_{a,b}(z)/z<1$ for $z\neq 0$.
\end{definition}
Agent $a$ thus moves in the direction of $b$'s opinion, but less than
the raw disagreement would dictate: she is \emph{receptive} to $b$'s
opinion (moves toward it) but \emph{resistant} (does not move all the
way). A typical example is the \emph{confirmation-bias} function
\begin{equation}\label{eq:conf-bias}
\beta_{a,b}(z)=z\,(1+\delta_{a,b}-|z|)/(1+\delta_{a,b})
\end{equation}
with $\delta_{a,b}>0$, whose attenuation factor $\beta_{a,b}(z)/z$ decreases with
$|z|=|\ovec{x}_b-\ovec{x}_a|$: more distant opinions are more strongly
discounted, and smaller values of $\delta_{a,b}$ produce stronger
confirmation bias, with $\delta_{a,b}\to 0$ approaching full dismissal
of maximally distant opinions.

\begin{definition}[Bias scheduler]
\label{def.bias-run}
Let $M=(\ovec{x}^0,\mu_N)$ be an $N$-agent AGOTS, let
$G=(A,E,I)\in\GraphSet$, and let
$\beta=\{\beta_{a,b}\}_{(b,a)\in E,\; b\neq a}$ be a family of
receptive-resistant bias functions for $G$.
The \emph{receptive-resistant bias scheduler} determined by
$(G,\beta)$ is the scheduler $\sigma_\beta$ with
$\sigma_\beta(\ovec{x},t)=(A,E^{\ovec{x}},I^{\ovec{x}})$, where, for
all distinct $a,b\in A$,
$I^{\ovec{x}}(b,a)=I_{b,a}\,\beta_{a,b}(\ovec{x}_b-\ovec{x}_a)/(\ovec{x}_b-\ovec{x}_a)$
if $(b,a)\in E$ and $\ovec{x}_b\neq \ovec{x}_a$,
$I^{\ovec{x}}(b,a)=I_{b,a}$ if $(b,a)\in E$ and $\ovec{x}_b=\ovec{x}_a$, and
$I^{\ovec{x}}(b,a)=0$ otherwise, while
$I^{\ovec{x}}(a,a)=1-\sum_{c\neq a}I^{\ovec{x}}(c,a)$ and
$E^{\ovec{x}}=\{(b,a)\in A\times A \mid I^{\ovec{x}}(b,a)>0\}$. The run
generated by $(\sigma_\beta,M)$ is called the
\emph{receptive-resistant bias run} over $(G,\beta)$.
\end{definition}

\noindent
Since $I^{\ovec{x}}(b,a)\leq I_{b,a}$ for distinct $a,b$, we have
$I^{\ovec{x}}(a,a)\geq I_{a,a}$ and
$\sigma_\beta(\ovec{x},t)\in\GraphSet$. Moreover, for $b\neq a$ and $z=\ovec{x}_b-\ovec{x}_a$,
$I^{\ovec{x}}(b,a)\,z=I_{b,a}\,\beta_{a,b}(z)$ (both sides vanish when
$z=0$, as $\beta_{a,b}(0)=0$), so applying the
update rule~\eqref{eq:model.degroot-disagreement} to
$\sigma_\beta(\ovec{x},t)$ recovers Eq.~\eqref{eq:bias}. The bias
scheduler depends on the opinion state but not on $t$.

\begin{remark}[Bounded confidence]\label{rem:bounded-confidence}
Other state-dependent updates are captured similarly. For instance,
the Hegselmann--Krause bounded-confidence update~\cite{rainer2002}, in
which each agent averages the opinions within confidence $c>0$ of her
own, is generated by the scheduler with
$I^{\ovec{x}}(b,a)=1/|N_a(\ovec{x})|$ if $b\in
N_a(\ovec{x})=\{b\in A:\,|\ovec{x}_b-\ovec{x}_a|\leq c\}$ and $0$
otherwise; the pairwise model of~\cite{deffuant2000} arises
analogously from state-dependent graphs whose only non-self edges are $(a,b),(b,a)$.
\end{remark}

\subsubsection{Partially-Synchronous Runs}
\label{sec.model.ps}

\begin{definition}[Partially synchronous scheduler and run]
Let $G=(A,E,I)\in\GraphSet$. A \emph{partially synchronous scheduler}
over $G$ is a graph scheduler $\sigma^{\mathsf{ps}}$ for $N$ agents
such that, for every $\ovec{x}\in[0,1]^N$ and every $t\in\nats$,
whenever
$\sigma^{\mathsf{ps}}(\ovec{x},t)=(A,E^{\ovec{x},t},I^{\ovec{x},t})$,
one has
$E^{\ovec{x},t}\setminus\{(a,a)\mid a\in A\}
\subseteq E\setminus\{(a,a)\mid a\in A\}$.
A run of an AGOTS $M$ is a \emph{partially synchronous run} over $G$
if it is generated by $(\sigma^{\mathsf{ps}},M)$ for some partially
synchronous scheduler $\sigma^{\mathsf{ps}}$ over $G$.
\end{definition}

\noindent
Each stage may activate any subset of the non-self edges of $G$, whose
influence values may remain fixed or vary over time.
Classical DeGroot and gossip runs are extremal special cases: the
former activates all non-self edges at every stage; the latter
exactly one.
The bias runs of~\cite{alvim-multiagentopinion-forte2024} likewise
arise as partially synchronous runs whose scheduler adjusts weights
to the current disagreements.

For a set $S$ of non-self edges of $G=(A,E,I)$, the influence graph
$G\!\upharpoonright\!S=(A,E^S,I^S)$ has $I^S(b,a)=I_{b,a}$ for $(b,a)\in S$, $I^S(b,a)=0$ for
$(b,a)\notin S$ with $b\neq a$, and
$I^S(a,a)=1-\sum_{c\neq a}I^S(c,a)$; its edges are
$E^S=S\cup\{(a,a)\mid a\in A,\ I^S(a,a)>0\}$.

\begin{definition}[Partially synchronous bias scheduler]
\label{def.model.psbias}
Let $G\in\GraphSet$ and let $\beta$ be a family of
receptive-resistant bias functions for $G$.
A \emph{partially synchronous bias scheduler} over $(G,\beta)$ is a graph
scheduler that applies at each time $t$ the bias scheduler of
$(G\!\upharpoonright\!S_t,\beta|_{S_t})$, for \emph{activation sets} $S_t$
of non-self edges of $G$ that may depend on $t$ and on the opinions.
\end{definition}

\subsection{Scheduler and Run Examples}

\begin{figure}[h!]
\centering
\begin{subfigure}[b]{0.40\columnwidth}
\centering
\begin{tikzpicture}[
  agent/.style={circle,draw,minimum size=4.6mm,inner sep=0pt,font=\scriptsize},
  infl/.style={draw,-{Latex[length=1.5mm,width=1.1mm]}},
  lab/.style={font=\scriptsize,inner sep=1pt}
]
  \node[agent] (1) {$1$};
  \node[agent, right=0.85cm of 1] (2) {$2$};
  \node[agent, right=0.85cm of 2] (3) {$3$};
  \foreach \i in {1,2,3}
    \draw[infl] (\i) to[loop above, min distance=4.5mm, looseness=7] node[lab,above] {$0.5$} (\i);
  \draw[infl] (1) to[bend left=22] node[lab,above] {$0.25$} (2);
  \draw[infl] (2) to[bend left=22] node[lab,below] {$0.5$} (1);
  \draw[infl] (2) to[bend left=22] node[lab,above] {$0.5$} (3);
  \draw[infl] (3) to[bend left=22] node[lab,below] {$0.25$} (2);
\end{tikzpicture}
\caption{The influence graph $G$.}
\label{fig.running-example}
\end{subfigure}
\hfill
\begin{subfigure}[b]{0.58\columnwidth}
\centering
\begin{tikzpicture}
\begin{axis}[scale only axis, width=0.74\linewidth, height=17mm,
  clip=false, xmin=0, xmax=500, ymin=0.15, ymax=0.95,
  xtick={0,250,500}, ytick={0.2,0.5,0.8},
  tick label style={font=\scriptsize}, label style={font=\scriptsize},
  xlabel={$t$}, xlabel style={yshift=5pt},
  axis lines=left, axis line style={-}, tick align=outside,
  legend style={font=\scriptsize, draw=none, fill=none,
    at={(1,1)}, anchor=north east, row sep=-3pt, inner sep=1pt},
  legend cell align=left, every axis plot/.append style={line width=0.5pt}]
\addplot[red!80!black, densely dashed] table[x=t,y=x1]{nonconsensus.dat};
\addplot[blue!85!black] table[x=t,y=x2]{nonconsensus.dat};
\addplot[green!45!black, dash dot] table[x=t,y=x3]{nonconsensus.dat};
\legend{agent 1, agent 2, agent 3}
\draw[gray, very thin] (axis cs:500,0.4435) -- ([xshift=3pt]axis cs:500,0.4435)
  node[anchor=north west,inner sep=0.5pt,font=\tiny,black] {$L_1$};
\draw[gray, very thin] (axis cs:500,0.5029) -- ([xshift=3pt]axis cs:500,0.5029)
  node[anchor=south west,inner sep=0.5pt,font=\tiny,black] {$L_3$};
\end{axis}
\end{tikzpicture}
\caption{Non-consensus under $\sigma^{\mathsf g}_\star$.}
\label{fig.nonconsensus}
\end{subfigure}
\caption{Graph $G$ of Example~\ref{ex.running-example} (a) and
opinions $\ovec{x}^t_a$ up to $t=500$ under the gossip scheduler of
Remark~\ref{rem:counter-example} (b).}
\label{fig.running-and-nonconsensus}
\Description{Left: a directed graph on agents 1, 2, 3, each with a
self-loop of weight 0.5; agent 1 influences agent 2 with weight 0.25,
agent 2 influences agent 1 with weight 0.5, agent 2 influences agent 3
with weight 0.5, and agent 3 influences agent 2 with weight 0.25.
Right: opinions of the three agents over 500 steps of a strongly fair
gossip run; agent 1 settles near 0.4435, agent 3 near 0.5029, and
agent 2 oscillates between them.}
\end{figure}
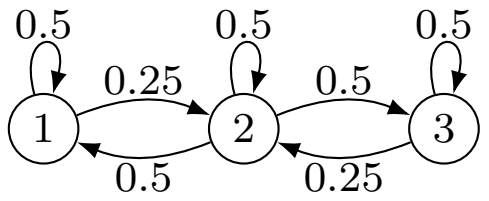
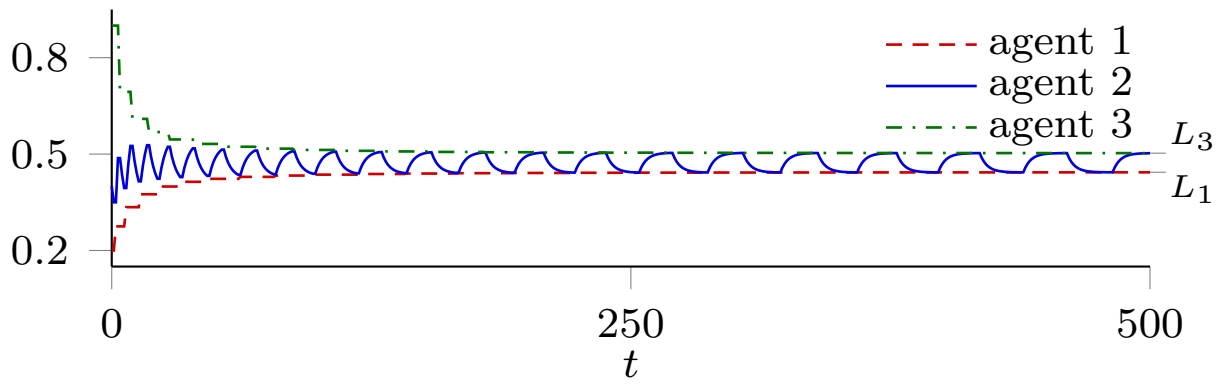

\begin{example}[A running example]\label{ex.running-example}
Let $M=(\ovec{x}^0,\mu_3)$ be the $3$-agent AGOTS with
$\ovec{x}^0=(0.2,0.4,0.9)$, and let $G=(A,E,I)\in\mathcal{G}_3$ be the
graph of Fig.~\ref{fig.running-example}.

\noindent\textbf{(1) Classical DeGroot run.}
The scheduler $\sigma^{\mathsf D}_G(\ovec{x},t)=G$ generates
\[
\ovec{x}^0
\xrightarrow{\,G\,}(0.3,0.475,0.65)
\xrightarrow{\,G\,}(0.3875,0.475,0.5625)\xrightarrow{\,G\,}\cdots
\]
\noindent\textbf{(2) Gossip run.}
The gossip scheduler $\sigma^{\mathsf g}$ over $G$ with activation
sequence $((2,1)(2,3)(1,2)(3,2))^\omega$ generates
\[
\ovec{x}^0
\xrightarrow{\,G^0\,}(0.3,0.4,0.9)
\xrightarrow{\,G^1\,}(0.3,0.4,0.65)
\xrightarrow{\,G^2\,}\cdots
\]
\noindent\textbf{(3) Bias run.}
With the confirmation-bias functions~\eqref{eq:conf-bias} and
$\delta_{1,2}=0.01$, $\delta_{2,1}=0.015$, $\delta_{2,3}=0.02$,
$\delta_{3,2}=0.025$, the bias run begins
\[
\ovec{x}^0
\xrightarrow{\,G^0_\beta\,}(0.28,0.424,0.772)
\xrightarrow{\,G^1_\beta\,}(0.342,0.45,0.657)
\xrightarrow{\,G^2_\beta\,}\cdots
\]
\noindent\textbf{(4) Partially synchronous run.}
Let $\sigma^{\mathsf{ps}}(\ovec{x},2t)=G\!\upharpoonright\!\{(2,1),(2,3)\}$
and
$\sigma^{\mathsf{ps}}(\ovec{x},2t+1)=G\!\upharpoonright\!\{(1,2),(3,2)\}$:
the extreme agents update at even stages, the middle one at odd
stages. The run begins
\[
\ovec{x}^0
\xrightarrow{\,G^0_{\mathsf{ps}}\,}(0.3,0.4,0.65)
\xrightarrow{\,G^1_{\mathsf{ps}}\,}(0.3,0.4375,0.65)
\xrightarrow{\,G^2_{\mathsf{ps}}\,}\cdots
\]
In Section~\ref{sec.consensus.broadcast} we show that all four runs converge
to consensus, numerically to $0.475$ (DeGroot), ${\approx}\,0.461$
(gossip), ${\approx}\,0.4747$ (bias), and $0.45$ (partially
synchronous): the same initial state, graph, and averaging rule may
thus yield, under different schedulers, different consensus values.
\end{example}

\begin{remark}[Strong Fairness and Dissensus]\label{rem:counter-example}
Following~\cite{aranda-fariness-concur2024}, a gossip run over $G$ is
\emph{strongly fair} if its activation sequence contains every
non-self edge of $G$ infinitely often; this does not ensure consensus.
Consider the gossip scheduler $\sigma^{\mathsf g}_\star$ over $G$ of Fig.~\ref{fig.running-example}
whose activation sequence is $w = w_1 \cdot w_2 \cdots$, where $w_n =
(1,2)^n\,(2,1)\,(3,2)^n\,(2,3)$ for each $n \geq 1$. The run of $M$ is
strongly fair, yet Lemma~\ref{lem:fading-dissensus} shows that $\ovec{x}^t_1$ and
$\ovec{x}^t_3$ converge to distinct limits $L_1<L_3$ (numerically
$L_1\approx 0.4435$, $L_3\approx 0.5029$), with $\liminf_t\ovec{x}^t_2=L_1$
and $\limsup_t\ovec{x}^t_2=L_3$ (Fig.~\ref{fig.nonconsensus}).
\end{remark}

\section{Main Consensus Result}
\label{sec.consensus}

Convergence to consensus is a classical question for opinion
dynamics on static influence graphs, where strong connectivity is
the standard assumption~\cite{Degroot1974,berger1981,golub2017,Fagnani2008,Emerico2019,Wang2022}.
In our framework the graph at stage $t$ is determined by the scheduler
and may change over time, so strong connectivity of a fixed underlying
graph does not guarantee consensus (Remark~\ref{rem:counter-example}).
What is needed instead is a
quantitative notion of how strongly agents influence each other over
time: \emph{$\epsilon$-bounded influence}
(Section~\ref{sec.consensus.bounded}). We then prove our main result,
the generating-set characterization
(Section~\ref{sec.consensus.genset}).

\subsection{Bounded Influence}
\label{sec.consensus.bounded}

\begin{definition}[Interval influence]\label{def.model.boundcomm}
Let $\coint{u}{v}=\{u,\ldots,v-1\}$ be a non-empty time interval and $\pi$ a run of an
AGOTS with $\GraphSeq(\pi)=\{G^t=(A,E^t,I^t)\}_{t\in\nats}$. Agent
$b$ \emph{influences} agent $a$ along $\pi$ over
$\coint{u}{v}$, written $\infcomm{b}{a}{u}{v}$, if there is a
sequence of agents $a_0,a_1,\ldots,a_{v-u}$ with $a_0=b$,
$a_{v-u}=a$, and $(a_n,a_{n+1})\in E^{u+n}$ for every
$0\leq n < v-u$.
\end{definition}

Thus $\infcomm{b}{a}{u}{v}$ holds iff there is a chain of edges
from $b$ to $a$ activated at consecutive time steps in
$\coint{u}{v}$; we call such a chain a \emph{time-ordered path} from
$b$ to $a$ over $\coint{u}{v}$. It has one edge per step, so it can
stay at an agent $c$ for a step only through the self-loop $(c,c)$,
i.e., if $c$ has positive self-influence at that step. Along it, $b$'s opinion can propagate
to $a$ during the interval. For instance, in the gossip run of
Example~\ref{ex.running-example}, the scheduler chooses the edge
$(3,2)$ at time $3$ and $(2,1)$ at time $4$, so
$\infcomm{3}{1}{3}{5}$: agent~$3$'s opinion at time $3$ reaches
agent~$1$ by time $5$, indirectly through agent~$2$; as agent~$1$
keeps her opinion at time $5$, also $\infcomm{3}{1}{3}{6}$.

Whether this indirect influence remains significant or fades as it
propagates is measured by aggregating the stochastic matrices of the
run (Eq.~\eqref{eq:matrix-update}) along the interval.

\begin{definition}[Cumulative influence matrix]\label{def.consensus.matinf}
Let $\pi$ be a run of an AGOTS and $\coint{u}{v}$ a non-empty
interval. The \emph{cumulative influence matrix} over
$\coint{u}{v}$ is $
\omat{\Lambda}^{\pi,\coint{u}{v}} = \omat{A}^{v-1}\cdots\omat{A}^{u}
$ ($\omat{\Lambda}^{\coint{u}{v}}$ if $\pi$ is clear).
\end{definition}

By construction, $\omat{\Lambda}^{\coint{u}{v}}$ is stochastic
(Lemma~\ref{lemma.proofs.stochprod}) and
$\ovec{x}^v = \omat{\Lambda}^{\coint{u}{v}}\ovec{x}^u$: it maps
opinions at time $u$ directly to opinions at time $v$. Moreover,
$\infcomm{b}{a}{u}{v}$ iff $\omat{\Lambda}^{\coint{u}{v}}_{a,b}>0$.
The entry $\omat{\Lambda}^{\coint{u}{v}}_{a,b}$ thus quantifies how
much of $b$'s opinion at time $u$ is retained in $a$'s opinion at
time $v$. This leads to the central notion of this section.

\begin{definition}[$\epsilon$-Bounded influence]\label{def.consensus.epsboundinf}
Let $\epsilon\in\reals_{>0}$, $\coint{u}{v}$ a non-empty time
interval, $M=(\ovec{x}^0,\mu_N)$ be an AGOTS, and $\pi$ be a run of $M$.
The influence of $b$ over $a$ is \emph{$\epsilon$-bounded} on
$\coint{u}{v}$, written $\infcommeps{b}{a}{u}{v}{\epsilon}$, if
$\infcomm{b}{a}{u}{v}$ and
$\omat{\Lambda}^{\pi,\coint{u}{v}}_{a,b}\geq\epsilon$.
\end{definition}

Thus $\epsilon$-bounded influence requires not merely that $b$'s
opinion can reach $a$, but that it does so with cumulative strength at
least $\epsilon$; the following example illustrates how this
distinction determines whether consensus is achieved.

\begin{example}\label{ex:bounded-influence}
\noindent\textbf{(1) $\epsilon$-bounded influence.}
For the partially synchronous run of
Example~\ref{ex.running-example}(4), the cumulative influence matrix
over each interval $[2n,2n+2)$ is
$\omat{\Lambda}^{[2n,2n+2)}
=\omat{A}^{2n+1}\omat{A}^{2n}
=\left[\begin{smallmatrix}
0.5 & 0.5 & 0\\
0.125 & 0.75 & 0.125\\
0 & 0.5 & 0.5
\end{smallmatrix}\right]$.
Its second column has all entries at least $0.5$, so
$\infcommeps{2}{a}{2n}{2n+2}{0.5}$ for every $a\in A$ and $n\in\nats$:
agent~$2$ exerts persistent $\epsilon$-bounded influence (with
$\epsilon=0.5$) on every agent, and the run converges to
consensus.

\noindent\textbf{(2) Fading influence.}
Consider the strongly fair run of Remark~\ref{rem:counter-example}, on
the strongly connected graph of Fig.~\ref{fig.running-example}. Each $w_n$ has length $2n+2$; let
$t_1=0$ and $t_{n+1}=t_n+2n+2$, so that $w_n$ occupies
$[t_n,t_{n+1})$. Direct computation gives
$\omat{\Lambda}^{[t_n,t_{n+1})}
=\left[\begin{smallmatrix}
1-\tfrac12(\tfrac34)^{n} & \tfrac12(\tfrac34)^{n} & 0\\
(\tfrac34)^{n}-(\tfrac{9}{16})^{n} & (\tfrac{9}{16})^{n} & 1-(\tfrac34)^{n}\\
\tfrac12\bigl[(\tfrac34)^{n}-(\tfrac{9}{16})^{n}\bigr] & \tfrac12(\tfrac{9}{16})^{n} & 1-\tfrac12(\tfrac34)^{n}
\end{smallmatrix}\right]$.
For each agent $b$, the minimum entry of column $b$ tends to $0$ as
$n\to\infty$, so for every $\epsilon>0$ and all large $n$, no agent has
$\epsilon$-bounded influence on every agent over $[t_n,t_{n+1})$: information
reaches every agent but its cumulative strength tends to vanish
(\emph{fading influence}).
Indeed, this run does not converge to consensus
(Lemma~\ref{lem:fading-dissensus}).
\end{example}

Over the AGOTS and graph of Example~\ref{ex.running-example},
classical conditions such as connectivity or strong
fairness thus do not determine convergence;
what separates the two runs is whether the scheduler sustains $\epsilon$-bounded
influence or allows it to fade.

Influence is measured over successive intervals: a \emph{time partition} is a strictly
increasing sequence $T=\{t_n\}_{n\in\nats}\subseteq\nats$, defining
the intervals $\coint{t_0}{t_1},\coint{t_1}{t_2},\ldots$; e.g., the
intervals $[2n,2n+2)$ of Example~\ref{ex:bounded-influence}(1)
correspond to $T=\{2n\}_{n\in\nats}$.

\subsection{Consensus via Generating Sets}
\label{sec.consensus.genset}

In fragmented or hierarchically organized networks, no single
agent need reach the whole population. Consensus may
nevertheless hold if a \emph{set} of agents collectively covers the
network with $\epsilon$-bounded influence, provided that set itself
converges to consensus.

\begin{definition}[Reachable set and generating set]
\label{def.consensus.genset}
Let $\epsilon>0$, $T=\{t_n\}_{n\in\nats}$ a time partition, $M$ an
AGOTS, and $\pi$ a run of $M$. For $a\in A$ and a non-empty time
interval $\coint{u}{v}$, the
\emph{$\epsilon$-reachable set} of $a$ on $\coint{u}{v}$ is
$R_\epsilon^{\pi,\coint{u}{v}}(a)=\{i\in A\mid
\infcommeps{a}{i}{u}{v}{\epsilon}\}$.
A set $\genset{F}{\pi}\subseteq A$ is a
\emph{$(T,\epsilon)$-generating set for $\pi$} if
$\bigcup_{a\in \genset{F}{\pi}}
R_\epsilon^{\pi,\coint{t_n}{t_{n+1}}}(a)=A$ for every $n\in\nats$; its elements are the
\emph{generators}.
\end{definition}

\begin{theorem}[Main Theorem: Consensus via generators in agreement]
\label{thm.consensus.agreement}
Let $\pi$ be a run of an AGOTS and $\genset{F}{\pi}\subseteq A$. If,
for some $\epsilon>0$ and time partition $T=\{t_n\}_{n\in\nats}$,
$\genset{F}{\pi}$ is a $(T,\epsilon)$-generating set for
$\pi$, then $\pi$ converges to consensus if and only if
$\genset{F}{\pi}$ converges to consensus in $\pi$.
\end{theorem}

The theorem is a reduction: it applies to networks in which no
single agent reaches the entire population, and reduces consensus
of the whole run to consensus of the generators. Unlike the source
strongly connected components of the classical theory
(cf.\ Theorem~\ref{thm.consensus.souragree}), a generating set may
itself receive influence from outside. Its proof is not an ergodicity
argument, as for the broadcast theorem
(Section~\ref{sec.consensus.broadcast}), but a direct contraction
argument.
For the scheduler of Remark~\ref{rem:counter-example}, on a strongly
connected graph, $\{1,3\}$ is a $(T,1/4)$-generating set for
$T=\{t_n\}_{n\geq1}$ (Example~\ref{ex:bounded-influence}(2)) though influenced by~$2$;
as the influence $1$ and $3$ receive from others is summable, they
converge, and consensus holds iff their limits coincide, e.g., from
$\ovec{x}^0=(1-\lambda,0,\lambda)$ for some $\lambda\approx0.436$
(cf.\ Lemma~\ref{lem:fading-dissensus}), $\{1,3\}$ reaches consensus
and thus, by Theorem~\ref{thm.consensus.agreement}, so does
$\{1,2,3\}$.

\begin{proof}
Write $F=\genset{F}{\pi}$ and $R=A\setminus F$, and reorder the
agents so that those of $F$ come first. For each $n$, split the
cumulative influence matrix $\matinf{t_n}{t_{n+1}}$ into blocks
$\matinf{t_n}{t_{n+1}}_{XY}$ ($X,Y\in\{F,R\}$), where
$\matinf{t_n}{t_{n+1}}_{XY}$ records the influence of
group $Y$ on group $X$.

If $\pi$ converges to consensus then so do the agents in $F$.
For the converse, suppose the agents in $F$ converge to a value
$v\in[0,1]$, and let $e_n=\norminf{\ovec{x}^{t_n}_{R}-v\ovec{1}}$
and $\eta_n=\norminf{\ovec{x}^{t_n}_{F}-v\ovec{1}}$, so that
$\eta_n\to 0$ (notation of Appendix~\ref{sec.prelimapp}). Since $F$ is a $(T,\epsilon)$-generating set,
every agent $i\in R$ satisfies $\infcommeps{a}{i}{t_n}{t_{n+1}}{\epsilon}$
for some $a\in F$, so every row of $\matinf{t_n}{t_{n+1}}_{RF}$ has
an entry at least $\epsilon$. As the matrix $\matinf{t_n}{t_{n+1}}$
is row stochastic and its entries are non-negative, this gives
$\norminf{\matinf{t_n}{t_{n+1}}_{RR}}\leq 1-\epsilon$ and
$\norminf{\matinf{t_n}{t_{n+1}}_{RF}}\leq 1$. Using
$\ovec{x}^{t_{n+1}}=\matinf{t_n}{t_{n+1}}\ovec{x}^{t_n}$ and the
row-stochasticity identity
$\matinf{t_n}{t_{n+1}}_{RR}\ovec{1}+\matinf{t_n}{t_{n+1}}_{RF}\ovec{1}=\ovec{1}$,
\[
\ovec{x}^{t_{n+1}}_{R}-v\ovec{1}
=\matinf{t_n}{t_{n+1}}_{RR}\bigl(\ovec{x}^{t_n}_{R}-v\ovec{1}\bigr)
+\matinf{t_n}{t_{n+1}}_{RF}\bigl(\ovec{x}^{t_n}_{F}-v\ovec{1}\bigr),
\]
whence $e_{n+1}\leq(1-\epsilon)\,e_n+\eta_n$. Given $\eta>0$,
pick $n_0$ with $\eta_n<\eta$ for all $n\geq n_0$; iterating,
$e_{n_0+m}\leq(1-\epsilon)^{m}e_{n_0}+\eta\sum_{k=0}^{m-1}(1-\epsilon)^k
\leq(1-\epsilon)^{m}e_{n_0}+\eta/\epsilon$ for every $m$, so
$\limsup_{n}e_n\leq\eta/\epsilon$. As $\eta>0$ is arbitrary,
$e_n\to 0$: the non-generators converge to $v$ along the partition.
Finally, for $t_n<t<t_{n+1}$,
$\norminf{\ovec{x}^{t}-v\ovec{1}}
=\norminf{\matinf{t_n}{t}\,(\ovec{x}^{t_n}-v\ovec{1})}
\leq\norminf{\ovec{x}^{t_n}-v\ovec{1}}\to 0$,
since $\matinf{t_n}{t}$ is row stochastic. Hence all agents
converge to $v$.
\end{proof}

As a consequence of Theorem~\ref{thm.consensus.agreement}, for runs
with a time-invariant edge set and weights bounded below by some
$I_{\min}>0$, consensus is determined by the \emph{source} strongly
connected components (SSCCs) of the graph, i.e., those
without incoming edges from other components. This extends the
classical characterization of consensus in the DeGroot model for
arbitrary graphs~\cite{Degroot1974,berger1981,golub2017} to
time-varying influence weights, assuming that each SSCC contains an
agent with a self-loop (implying the aperiodicity the classical
result requires). For bias dynamics, whose weights depend on the
opinions, \cite{alvim-multiagentopinion-forte2024} gives such a
characterization without self-loops or weight floors.

\begin{theorem}[Consensus and source SCCs]
\label{thm.consensus.souragree}
Let $\pi$ be a run of an AGOTS with graph sequence
$\{G^t=(A,E,I^t)\}_{t\in\nats}$.
Suppose $\inf_t I^t_{j,i}>0$ for all $(j,i)\in E$,
and that each SSCC of $(A,E)$ contains an agent with a self-loop.
Then $\pi$ converges to consensus iff the agents of all
SSCCs of $(A,E)$ converge to consensus in $\pi$.
\end{theorem}

The following example applies Theorem~\ref{thm.consensus.agreement}
to a class of partially synchronous bias runs whose edge sets and influences vary
along the run.

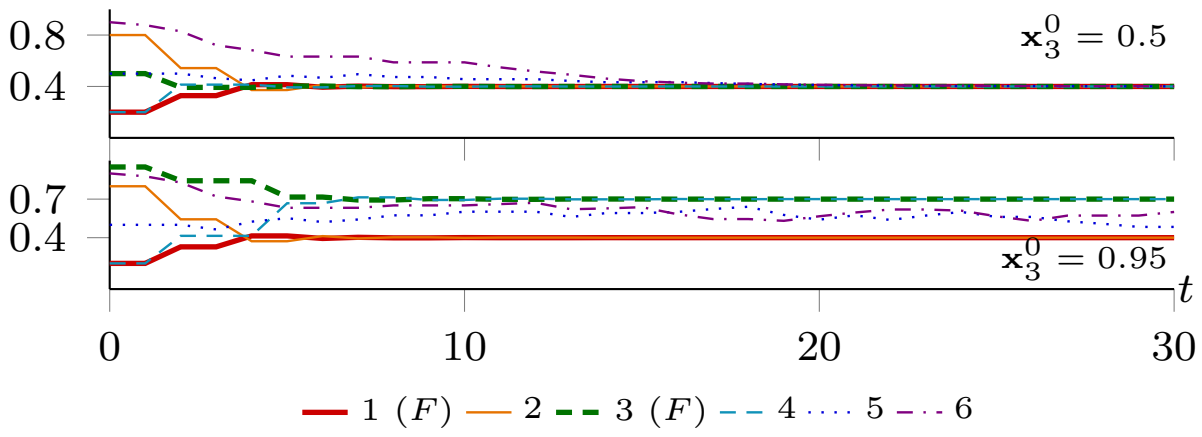
\begin{figure}[t]
\centering
\begin{subfigure}[b]{0.43\columnwidth}
\centering
\begin{tikzpicture}[
  agent/.style={circle,draw,minimum size=4.2mm,inner sep=0pt,font=\scriptsize},
  genset/.style={agent,fill=black!12},
  infl/.style={draw,-{Latex[length=1.4mm,width=1mm]}},
  lab/.style={font=\tiny,inner sep=0.8pt}
]
  \node[genset] (1) at (0,1.15)    {$1$};
  \node[agent]  (2) at (0.95,1.15) {$2$};
  \node[genset] (3) at (2.05,1.15) {$3$};
  \node[agent]  (4) at (3.0,1.15)  {$4$};
  \node[agent]  (5) at (0.7,0)     {$5$};
  \node[agent]  (6) at (2.3,0)     {$6$};
  \draw[infl] (1) to[loop above,min distance=4mm,looseness=7]
      node[lab,above] {$0.5$} (1);
  \draw[infl] (3) to[loop above,min distance=4mm,looseness=7]
      node[lab,above] {$0.5$} (3);
  \draw[infl] (5) to[loop below,min distance=4mm,looseness=7]
      node[lab,below] {$0.3$} (5);
  \draw[infl] (6) to[loop below,min distance=4mm,looseness=7]
      node[lab,below] {$0.3$} (6);
  \draw[infl] (1) to[bend left=22] node[lab,above] {$1$} (2);
  \draw[infl] (2) to[bend left=22] node[lab,below] {$0.5$} (1);
  \draw[infl] (3) to[bend left=22] node[lab,above] {$1$} (4);
  \draw[infl] (4) to[bend left=22] node[lab,below] {$0.5$} (3);
  \draw[infl] (1) -- node[lab,pos=0.45,left]  {$0.25$} (5);
  \draw[infl] (3) -- node[lab,pos=0.2,below right=-1pt] {$0.25$} (5);
  \draw[infl] (2) -- node[lab,pos=0.2,below left=-1pt] {$0.25$} (6);
  \draw[infl] (4) -- node[lab,pos=0.45,right] {$0.25$} (6);
  \draw[infl] (5) to[bend left=12] node[lab,above] {$0.2$} (6);
  \draw[infl] (6) to[bend left=12] node[lab,below] {$0.2$} (5);
\end{tikzpicture}
\captionsetup{justification=centering}
\caption{Underlying graph $G$ with base influences. Generating set $F$~shaded.}
\label{fig.genset-graph}
\end{subfigure}
\hfill
\begin{subfigure}[b]{0.55\columnwidth}
\centering
\begin{tikzpicture}
\pgfplotsset{gsplot/.style={scale only axis, width=0.80\linewidth,
  height=8.5mm, xmin=0, xmax=30, ymin=0, ymax=1,
  tick label style={font=\scriptsize}, label style={font=\scriptsize},
  axis lines=left, axis line style={-}, tick align=outside,
  every axis plot/.append style={line width=0.45pt}},
  gs1/.style={red!80!black, line width=1pt},
  gs2/.style={orange!90!black},
  gs3/.style={green!45!black, line width=1pt, densely dashed},
  gs4/.style={cyan!70!black, densely dashed},
  gs5/.style={blue!85!black, dotted}, gs6/.style={violet, dash dot}}
\begin{axis}[gsplot, name=top, xtick={0,10,20,30}, xticklabels={},
  ytick={0.4,0.8}]
\addplot[gs1] table[x=t,y=x1]{genset.dat};
\addplot[gs2] table[x=t,y=x2]{genset.dat};
\addplot[gs3] table[x=t,y=x3]{genset.dat};
\addplot[gs4] table[x=t,y=x4]{genset.dat};
\addplot[gs5] table[x=t,y=x5]{genset.dat};
\addplot[gs6] table[x=t,y=x6]{genset.dat};
\node[font=\tiny, anchor=north east, inner sep=1pt] at (axis cs:30,1)
  {$\ovec{x}^0_3=0.5$};
\end{axis}
\begin{axis}[gsplot, at={(top.south west)}, anchor=north west,
  yshift=-1.5mm, xtick={0,10,20,30}, ytick={0.4,0.7},
  xlabel={$t$}, xlabel style={at={(1,0)}, anchor=west, xshift=0.5pt, inner sep=0pt},
  legend style={font=\tiny, draw=none, fill=none,
    at={(xticklabel cs:0.5)}, anchor=north, yshift=-0.5pt, inner sep=0.5pt},
  legend columns=6, legend cell align=left,
  legend image code/.code={\draw[#1] (0cm,0cm) -- (0.3cm,0cm);}]
\addplot[gs1] table[x=t,y=x1]{genset-dis.dat};
\addplot[gs2] table[x=t,y=x2]{genset-dis.dat};
\addplot[gs3] table[x=t,y=x3]{genset-dis.dat};
\addplot[gs4] table[x=t,y=x4]{genset-dis.dat};
\addplot[gs5] table[x=t,y=x5]{genset-dis.dat};
\addplot[gs6] table[x=t,y=x6]{genset-dis.dat};
\node[font=\tiny, anchor=south east, inner sep=1pt] at (axis cs:30,0.02)
  {$\ovec{x}^0_3=0.95$};
\legend{1 ($F$), 2, 3 ($F$), 4, 5, 6}
\end{axis}
\end{tikzpicture}
\caption{Opinion evolution.}
\label{fig.genset-evolution}
\end{subfigure}
\caption{Graph (a) and opinion evolution (b) of Example~\ref{ex:genset}.}
\label{fig.genset-running}
\Description{Left: the underlying graph, a directed graph on six agents; agents 1 and 3
(shaded) have self-loops of weight 0.5; agent 1 influences agent 2
with weight 1 and agent 2 influences agent 1 with weight 0.5, and
likewise for agents 3 and 4; agents 1 and 3 influence agent 5, and
agents 2 and 4 influence agent 6, each with weight 0.25; agents 5 and
6 influence each other with weight 0.2 and have self-loops of weight
0.3. Right: the opinions of the six agents over 30 steps of two runs
with the same random activation sets: from the initial state of the
example all converge to 0.4 (top); with the initial opinion of agent 3
raised to 0.95, agents 1 and 2 settle at 0.4, agents 3 and 4 at 0.7,
and, after a short transient, agents 5 and 6 fluctuate between these
values (bottom).}
\end{figure}

\begin{example}[Consensus from generating set]
\label{ex:genset}
Let $G=(A,E,I)$ be the graph of Fig.~\ref{fig.genset-graph} and $\beta$
the confirmation-bias family~\eqref{eq:conf-bias} with
$\delta_{a,b}=\delta=0.05$. Consider any partially synchronous bias
scheduler $\sigma$ over $(G,\beta)$ whose activation sets (Definition~\ref{def.model.psbias}), possibly random or
opinion-dependent, contain $(1,2)$ iff $(2,1)$ and $(3,4)$ iff $(4,3)$,
and such that, for some $K$, any $K$ consecutive ones include both pairs, $(1,5)$ or
$(3,5)$, and $(2,6)$ or $(4,6)$. We show that the run of
$\sigma$ from any $\ovec{x}^0$ converges to consensus iff $2\ovec{x}^0_1+\ovec{x}^0_2=2\ovec{x}^0_3+\ovec{x}^0_4$.

\textbf{Changing influences.} The influence graphs $G^t$ of the run change dynamically with the activation sets and the opinions, as the implementation in the supplementary material shows.

\textbf{Generating set.}
Active non-self edges $(b,a)$ have weight at least $\rho I_{b,a}$,
with $\rho=\delta/(1+\delta)$, and agents $1,3,5,6$ keep self-influence at
least $3/10$. Along time-ordered paths (Appendix~\ref{app.genset}),
agents $1$ and $3$ together reach every agent over each
$[2Kn,2Kn+2K)$ with cumulative influence at least
$\epsilon=(\rho^2/4)(3/10)^{2K}$: $F=\{1,3\}$, though influenced by $2$
and $4$, is a $(T,\epsilon)$-generating set for $T=\{2Kn\}_{n\in\nats}$.

\textbf{Convergence.}
Agents $1$ and $2$ are influenced only by each other. An activation of
the pair moves them by $\beta_{1,2}(z)/2$ and $-\beta_{1,2}(z)$, with
$z=\ovec{x}_2-\ovec{x}_1$, which preserves $2\ovec{x}_1+\ovec{x}_2$ and
shrinks $|z|$ by a factor at most $\max(1/2,1-3\rho/2)<1$. So
$\ovec{x}_1,\ovec{x}_2\to(2\ovec{x}^0_1+\ovec{x}^0_2)/3$, likewise
$\ovec{x}_3,\ovec{x}_4\to(2\ovec{x}^0_3+\ovec{x}^0_4)/3$, and
Theorem~\ref{thm.consensus.agreement} gives the claim. For
$\ovec{x}^0=(0.2,0.8,0.5,0.2,0.5,0.9)$ both limits are $0.4$; with
$\ovec{x}^0_3=0.95$ they are $0.4$ and $0.7$
(Fig.~\ref{fig.genset-evolution}: same random activation sets, $K=3$).

\textbf{What the reduction adds.}
No agent reaches both $1$ and $3$, so no condition based on a single
influential agent applies. Let each $S_t$ contain every non-self edge of
$G$, with $(6,5)$ only at the times $2^j$. From $\ovec{x}^0$ above, the
run converges to consensus, yet Theorem~\ref{thm.consensus.souragree},
which extends the classical SSCC characterization to time-varying
influence weights, does not apply to it, even after grouping steps into
blocks: it needs a fixed edge set with a weight floor, whereas a block
keeps $(6,5)$ iff it contains some $2^j$, with a weight decaying
geometrically in its length (Appendix~\ref{app.genset}). Consensus
depends on the initial opinions: the influences alone do not force
agreement.
\end{example}

\section{Other Consensus Results}
\label{sec.consensus.broadcast}
We conclude the technical part of this paper with by-products of the
notion of $\epsilon$-bounded influence (Section~\ref{sec.consensus.bounded}).
Theorem~\ref{thm.consensus.concepsbroad} below guarantees consensus
with a sufficient condition on $\epsilon$-bounded influence: on every
interval of some time partition, some agent, possibly a different one
each time, has $\epsilon$-bounded influence on every agent. Its proof
uses classical ergodicity arguments. From this theorem we recover and
generalize the consensus results of the classical models.

\begin{definition}[Broadcast
agents]\label{def.consensus.broadcast}
Let $\coint{u}{v}$ be a non-empty time interval, $\pi$ a run of an
AGOTS, and $\epsilon \in \reals_{>0}$. An agent $a$ is a
\emph{broadcast agent} (resp.\ an \emph{$\epsilon$-broadcast agent}) on
$\coint{u}{v}$ for $\pi$ if $\infcomm{a}{i}{u}{v}$ (resp.\
$\infcommeps{a}{i}{u}{v}{\epsilon}$) for every $i\in A$; the sets of
such agents are denoted $B^{\pi,\coint{u}{v}}$ and
$B_\epsilon^{\pi,\coint{u}{v}}$.
\end{definition}

\begin{theorem}[Consensus via $\epsilon$-broadcast agents]
\label{thm.consensus.concepsbroad}
Let $\pi$ be a run of an AGOTS. If, for some
$\epsilon>0$ and time partition $T=\{t_n\}_{n\in\nats}$,
$B_\epsilon^{\pi,\coint{t_n}{t_{n+1}}}\neq\emptyset$ for every
$n$, then $\pi$ converges to consensus.
\end{theorem}

In Example~\ref{ex:bounded-influence}(1), agent~$2$ is a
$0.5$-broadcast agent on every $[2n,2n+2)$, so the theorem
yields consensus of the run of
Example~\ref{ex.running-example}(4). In
Example~\ref{ex:bounded-influence}(2), agents~$1$ and~$2$ are
broadcast agents on every $[t_n,t_{n+1})$, but for every
$\epsilon>0$ only finitely many of these intervals have an $\epsilon$-broadcast
agent, and that run does not converge to consensus.

The intervals may grow in length without bound, and no lower bound is
imposed on the individual weights $I^t_{j,i}$: the bound $\epsilon$
concerns the cumulative influence over each interval, not the weights
at individual steps. The following example separates the two
conditions.

\begin{example}[Broadcast without weight floors]\label{ex:no-floor}
Let $A=\{1,2\}$ and let $T=\{t_n\}_{n\in\nats}$ be the time
partition with $t_0=0$ and $t_{n+1}=t_n+n+1$. Consider the run in
which, at every $t\in\coint{t_n}{t_{n+1}}$, agent~$1$ is
influenced only by herself ($I^t_{1,1}=1$) and agent~$2$ receives
weight $I^t_{1,2}=1/(n+2)$ from agent~$1$ (and $I^t_{2,2}=1-1/(n+2)$).
The positive weights along the run have infimum $0$, so no
uniform per-step lower bound exists. Yet the cumulative influence
of agent~$1$ over agent~$2$ on $\coint{t_n}{t_{n+1}}$ is
$1-(1-1/(n+2))^{n+1}\geq 1/2$, so agent~$1$ is an $\epsilon$-broadcast
agent on every interval with $\epsilon=1/2$, and
Theorem~\ref{thm.consensus.concepsbroad} yields consensus (to
$\ovec{x}^0_1$).
Conversely, the run of Remark~\ref{rem:counter-example} has all its
positive weights in $\{1/4,1/2,3/4,1\}$, a uniform floor, yet does not
converge to consensus; by the contrapositive of
Theorem~\ref{thm.consensus.concepsbroad}, for no $\epsilon>0$ and time
partition does every interval have an $\epsilon$-broadcast agent. The two
conditions are thus incomparable.
\end{example}

\begin{remark}[Convergence rate]\label{rem:rate}
Let $\epsilon$ and $T=\{t_n\}_{n\in\nats}$ satisfy the hypothesis of
Theorem~\ref{thm.consensus.concepsbroad}, and let
$d(\ovec{x})=\max_i\ovec{x}_i-\min_i\ovec{x}_i$ be the opinion diameter.
Lemmas~\ref{lemma.prelim.contraction} and~\ref{lemma.proofs.broadscr} give
$d(\ovec{x}^{t_n})\leq(1-\epsilon)^n\,d(\ovec{x}^0)$ for every
$n$. If moreover every interval of $T$ has length at most $\Delta$, then
$d(\ovec{x}^{t})\leq(1-\epsilon)^{\lfloor (t-t_0)/\Delta\rfloor}
d(\ovec{x}^0)$ for every $t\geq t_0$, as $d$ never increases.
\end{remark}

We now derive consequences of this theorem, first for runs with a
time-invariant edge set but possibly varying weights.

\begin{theorem}[Rooted connectivity]\label{thm.consensus.censta}
Let $\pi$ be a run of an AGOTS with graph sequence
$\{G^t=(A,E,I^t)\}_{t\in\nats}$. If there exist $a\in A$ with
$(a,a)\in E$ and $I_{\min}>0$ such that $a$ has a path in $E$ to every
$i\in A$ and $I^t_{j,i}\geq I_{\min}$ for all $t$ and $(j,i)\in E$,
then $\pi$ converges to consensus.
\end{theorem}
The intuition is that a static edge set, combined with a root agent
$a$ that has a self-loop and reaches every other agent, and a
uniform lower bound on weights, makes $a$ an $\epsilon$-broadcast
agent on every interval of length $N$, with $\epsilon=(I_{\min})^N$:
the self-loop lets $a$ retain its opinion across time steps, so the
broadcast effect accumulates rather than washing out. When every agent
can reach every other through a directed path (i.e., $(A,E)$ is
\emph{strongly connected}), the choice of root agent becomes
irrelevant.

\begin{corollary}[Strong connectivity]\label{col.consensus.strcon}
Let $\pi$ be a run of an AGOTS with graph sequence
$\{G^t=(A,E,I^t)\}_{t\in\nats}$, $(A,E)$
strongly connected, and $(a,a)\in E$ for some $a\in A$. If there
exists $I_{\min}>0$ such that $I^t_{j,i}\geq I_{\min}$ for all
$t$ and $(j,i)\in E$, then $\pi$ converges to consensus.
\end{corollary}

A directed graph $(A,E)$ is \emph{aperiodic} if the greatest common
divisor of the lengths of its cycles is $1$. Any self-loop gives a
cycle of length $1$, so aperiodicity is strictly weaker than the
existence of a self-loop (e.g., a graph with cycles of lengths $2$
and $3$ is aperiodic without self-loops). Using
Theorem~\ref{thm.consensus.concepsbroad}, we also derive the seminal
consensus result for the DeGroot model~\cite{Degroot1974}.

\begin{corollary}[DeGroot consensus]
\label{cor.consensus.degroot}
Let $G=(A,E,I)\in\GraphSet$ with $(A,E)$ strongly connected and
aperiodic. Then every classical DeGroot run over $G$ converges to
consensus.
\end{corollary}

As the reader may know, the aperiodicity condition is essential: if $A=\{1,2\}$ with
$I_{2,1}=I_{1,2}=1$, the only cycle has length $2$, and the agents
swap opinions at every step.

In these derivations the uniform bound $I_{\min}$ is an assumption
of the recovered classical settings, used only to produce an
$\epsilon$-broadcast witness;
Theorem~\ref{thm.consensus.concepsbroad} itself requires no such
bound (Example~\ref{ex:no-floor}).

The next result relaxes the broadcast requirement under a weight
floor: it suffices that each interval contains a sub-interval of bounded
length on which some agent merely reaches every agent.

\begin{theorem}[Consensus via recurrent broadcast]
\label{thm.consensus.convbouint}
Let $\pi$ be a run of an AGOTS, $\Delta\in\nats_{>0}$,
$I_{\min}>0$, and $T=\{t_n\}_{n\in\nats}$ a time partition. If
$I^t_{j,i}\geq I_{\min}$ for all $t$ and $(j,i)\in E^t$, and
$t_{n+1}-t_n\ge\Delta$ and $B^{\pi,\coint{t_n}{t_n+\Delta}}\neq\emptyset$
for every $n$, then $\pi$ converges to consensus.
\end{theorem}

The lower bound $I_{\min}$ on the weights of active edges converts the plain
broadcast within the first $\Delta$ steps of each interval into an
$\epsilon$-broadcast: along a time-ordered path of $\Delta$
edges, each carrying weight at least $I_{\min}$, the cumulative
influence is at least $(I_{\min})^\Delta$. This captures settings
where interactions are sparse but recurrent: in a large organization
where not all members interact directly, consensus is guaranteed
provided that within each bounded period some member's opinion
propagates to all members.

As shown in Example~\ref{ex:bounded-influence}(2), and as already
observed in~\cite{aranda-fariness-concur2024}, strong fairness does
not guarantee consensus. For opinion-dynamics gossip protocols,
Aranda et al.~\cite{aranda-fariness-concur2024}
introduce a strictly stronger notion, $m$-bounded fairness, which
requires that $m$ adjacent complete windows of edge activations
recur in every suffix of the run; it is weaker than the $k$-fairness
of~\cite{dershowitz2003bounded}, which requires \emph{every} window
of length $k$ to be complete.

\begin{definition}[$m$-bounded fairness, \cite{aranda-fariness-concur2024}]
\label{def.mk-fairness}
Let $G=(A,E,I)\in\GraphSet$, $\sigma^{\mathsf g}$ a gossip scheduler
over $G$, $M$ an AGOTS, and $\pi$ the run generated by
$(\sigma^{\mathsf g},M)$, with activation sequence $w$. For
$m,k\in\nats_{>0}$, a \emph{$k$-window} of $w$ is a contiguous subsequence of length $k$,
and is \emph{complete} if every non-self edge of $E$ appears in it.
The run $\pi$ is \emph{$(m,k)$-fair} if every suffix of $w$ contains
a concatenation of $m$ complete $k$-windows, and \emph{$m$-bounded fair} if
it is $(m,k)$-fair for some $k$.
\end{definition}

The same work shows that $m$-bounded fairness with $m\geq|A|-1$ guarantees
consensus for gossip runs over strongly connected, \emph{puppet-free}
graphs ($I_{b,a}<1$ for every $(b,a)\in E$), which we recover from
Theorem~\ref{thm.consensus.convbouint}. As a gossip step uses only the
weight of the activated edge, the corollary below also holds, as
in that work, for weights $I_{b,a}\in(0,1)$ that are not normalized.

\begin{corollary}[Consensus under $m$-bounded fair gossip]
\label{cor.mk-fairness}
Let $G=(A,E,I)\in\GraphSet$ with $(A,E)$ strongly connected and
$I_{b,a}<1$ for every $(b,a)\in E$, let $\sigma^{\mathsf g}$ be a
gossip scheduler over $G$, and let $M$ be an AGOTS. If the run
generated by $(\sigma^{\mathsf g},M)$ is $m$-bounded fair with
$m\geq|A|-1$, then it converges to consensus.
\end{corollary}

We apply the notions of Definition~\ref{def.mk-fairness} to the
sequence $S_0S_1\cdots$ of activation sets, an edge appearing in a window if it
belongs to one of its sets. The ratio $\beta_{a,b}(z)/z$
in~\eqref{eq:conf-bias} is at least
$\delta_{a,b}/(1+\delta_{a,b})$, so the argument of
Corollary~\ref{cor.mk-fairness} extends to $m$-bounded fair
partially synchronous bias runs, a class that includes the synchronous and the
$m$-bounded fair gossip forms of the bias model.

\begin{corollary}[Fair partially synchronous bias]
\label{cor.consensus.bias}
Let $G=(A,E,I)\in\GraphSet$ with $(A,E)$ strongly connected and
$(a,a)\in E$ for every $a\in A$, let $\beta$ be the
confirmation-bias family~\eqref{eq:conf-bias} with
$\delta_{a,b}>0$ for each $(b,a)\in E$ with $b\neq a$, let
$\sigma$ be a partially synchronous bias scheduler over $(G,\beta)$,
and let $M$ be an AGOTS. If the run generated by $(\sigma,M)$ is
$m$-bounded fair with $m\geq|A|-1$, then it converges to consensus.
\end{corollary}

With all non-self edges active at every step, this recovers the
confirmation-bias case, with self-loops, of the consensus theorem
for strongly connected graphs
of~\cite{alvim-multiagentopinion-forte2024}. The
hypothesis that every agent has a self-loop, i.e., is influenced by
her own opinion, is natural and common in consensus and opinion
dynamics~\cite{jadbabaie2003,ren2005,moreau2005,cao2008,Alvim2023}.

The notion of $m$-bounded fairness is shown
in~\cite{aranda-fariness-concur2024} to be random-inclusive: every gossip run
whose edges are selected independently from a fixed distribution with positive
probability on every non-self edge is almost surely $m$-bounded
fair. The proof applies equally to activation sets drawn independently
from a fixed distribution under which every non-self edge is active with
positive probability. By random-inclusiveness, Corollary~\ref{cor.mk-fairness}
also recovers, by run-based reasoning, the almost-sure consensus of randomized
gossip protocols (cf.~\cite{Fagnani2008}), and Corollary~\ref{cor.consensus.bias}
gives almost-sure consensus for partially synchronous bias runs with such
random activation sets.

\begin{remark}[Weak ergodicity]\label{rem:ergodic}
The hypothesis of Theorem~\ref{thm.consensus.concepsbroad} is
equivalent to weak ergodicity of $\{\omat{A}^t\}_{t\in\nats}$
(Lemma~\ref{lemma.proofs.ergequiv}), so the theorem is classical in
content. Hence Theorem~\ref{thm.consensus.agreement} goes beyond it
only on runs whose sequence $\{\omat{A}^t\}$ is not weakly ergodic: from some
time on, the influences alone do not force agreement
(Example~\ref{ex:genset}). In the cumulative matrix, the column of an
$\epsilon$-broadcast agent is bounded below by $\epsilon$, a
quantitative form of the strongly rooted graphs of~\cite{cao2008}.
\end{remark}

\section{Concluding Remarks and Related Work}
\label{sec.relatedworks}

This paper introduced GOTS and their averaging-based specialisation
AGOTS.
Theorem~\ref{thm.consensus.agreement} characterizes consensus of
a run by that of a generating set, and
Theorem~\ref{thm.consensus.concepsbroad} guarantees consensus when,
on each interval of some time partition, some agent is an
$\epsilon$-broadcast agent, for a fixed $\epsilon>0$.
Unlike the per-step weight floors of the switching-topology line,
the only uniformity $\epsilon$-bounded influence requires is the bound
$\epsilon$ on cumulative influence per interval
(Example~\ref{ex:no-floor}).

Beyond re-deriving the classical results, the framework yields
guarantees not covered by the fixed-graph characterizations: consensus in
fragmented networks with time-varying edge sets where no agent
reaches the whole population (via generating sets), consensus under
fairness beyond gossip (Corollary~\ref{cor.consensus.bias}), and a quantitative separation
between influence that persists and influence that fades
(Example~\ref{ex:bounded-influence}). These are the questions the
scheduler-based view is meant to answer, and they are what recovering
the classical theorems as corollaries is in service of.

Bounded-confidence models~\cite{deffuant2000,rainer2002} can be
specified as AGOTS (Remark~\ref{rem:bounded-confidence}), but their
hard confidence thresholds can disconnect the influence graph, whose
edges depend on the state, so $\epsilon$-bounded influence need
not persist, consistent with their clustering;
covering them quantitatively and developing polarisation results are
left for future work.

The switching-topology
line~\cite{jadbabaie2003,ren2005,moreau2005,cao2008,touri2014} assumes
self-loops for all agents (for random chains, strong aperiodicity) and imposes connectivity conditions on the
union of graphs, from qualitative (spanning
tree, joint connectivity) to quantitative (uniform lower bound on
weights, infinite flow). Any of these conditions that guarantees consensus for every initial
time and state implies weak ergodicity, hence the hypothesis of
Theorem~\ref{thm.consensus.concepsbroad}
(Remark~\ref{rem:ergodic}); what our condition adds is a witness
that scheduler classes can guarantee by construction. Infinite
flow~\cite{touri2014} alone does not suffice: the run of
Remark~\ref{rem:counter-example} has self-loops, a uniform weight
floor, and infinite flow (every cut carries infinite total weight), yet
does not converge to consensus.

The gossip
line~\cite{aranda-fariness-concur2024,Fagnani2008,Shi2016,Emerico2019,Wang2022}
instead analyses asynchronous pairwise (or small-group) updates;
\cite{Shi2016} studies finite-time rather than asymptotic consensus,
\cite{Emerico2019} extends gossip to random group interactions,
and~\cite{Wang2022} surveys gossip variants and studies randomised
gossip on the unit circle.

Averaging with weights that depend on time and on the current
opinions is already the general model of~\cite{rainer2002}. Our
results add a cumulative measure of influence along time-ordered
paths, $\epsilon$-bounded influence, and with it the generating-set
reduction for fragmented settings
(Theorem~\ref{thm.consensus.agreement}).

A related line studies agents that may fall silent, temporarily
withholding influence. In the memoryless spiral-of-silence model
of~\cite{aranda2025spiral}, agents may stop voicing their opinions,
and thus influencing others, while still being influenced. Such dynamics are again particular AGOTS runs,
silence corresponding to the deactivation of an agent's outgoing edges; our
results guarantee that consensus survives it when the
silences do not fade the cumulative coverage required by
$\epsilon$-bounded influence.

Other work designates distinguished agents a priori: in
leader-follower and containment control~\cite{ji2008containment},
followers converge to the convex hull of exogenous leaders, and with
stubborn agents~\cite{ghaderi2014opinion} that never update,
consensus generically fails and the analysis concerns the
equilibrium. In both, the distinguished agents receive no influence; a
generating set, by contrast, is defined by the run's cumulative
influence, may itself be influenced from outside, and yields a
characterization of consensus, not a sufficient protocol.

\section*{Acknowledgments}

This work has been partially supported by the CNRS
project TOBIAS under the MITI interdisciplinary
program and the ECOSNORD Project BRAINS C26M02.

\bibliographystyle{plainnat}
\bibliography{bibliography,bibliography-extra}

\clearpage
\appendix
\section{Preliminaries}
\label{sec.prelimapp}

We assume familiarity with some concepts from matrix analysis and Markov chains theory.
Vectors are columns. For $\ovec{x}\in\reals^N$ and $X\subseteq\{1,\ldots,N\}$,
$\ovec{x}_X$ is the restriction of $\ovec{x}$ to the coordinates in $X$, and
$\ovec{1}$ is the all-ones vector; for a matrix $\omat{P}$ and
$X,Y\subseteq\{1,\ldots,N\}$, $\omat{P}_{XY}$ is the block of $\omat{P}$ with
rows in $X$ and columns in $Y$.

\subsection{Markov Chains}

For $N\in\nats_{>0}$, a square matrix $\omat{P}=(p_{i,j})\in\reals^{N\times N}$ is
\emph{(row) stochastic} iff $0\leq p_{i,j}\leq 1$ for all
$1\leq i,j\leq N$ and $\sum_{j=1}^N p_{i,j}=1$ for all $i$.
In this paper we use the standard averaging-dynamics convention:
given a sequence $\{\omat{P}_n\}_{n\in\nats}$ of row-stochastic
matrices and an initial
column vector $\ovec{x}^0\in\reals^N$, the
state at time $n$ is
\[
\ovec{x}^n=\omat{P}_{n-1}\cdots\omat{P}_0\,\ovec{x}^0.
\]

For $s\in\nats$ and $n\geq 1$, the \emph{cumulative transition
matrix} $\omat{H}_{s,n}$ is the product of $n$ factors
\[
\omat{H}_{s,n}=\omat{P}_{s+n-1}\cdots\omat{P}_s,
\]
with $\omat{H}_{s,0}=\omat{I}$ (the identity matrix). For a run of an
AGOTS, $\omat{P}_n=\omat{A}^n$ and $\omat{H}_{s,n}=\matinf{s}{s+n}$, with
$\matinf{s}{s}=\omat{I}$. Superscripts on $\omat{A}$ index time, not
powers; a power is written $(\omat{A})^k$.

The \emph{scrambling coefficient} of a stochastic matrix $\omat{P}$,
written $\{\omat{P}\}$, is defined by
\[
\{\omat{P}\}=\min_{i,k}\sum_j\min(p_{i,j},\,p_{k,j}).
\]
This is the overlap form $1-\tau_{\mathrm{Dob}}(\omat{P})$ of the
Dobrushin coefficient
$\tau_{\mathrm{Dob}}(\omat{P})=\frac12\max_{i,k}\sum_j|p_{i,j}-p_{k,j}|$~\cite{seneta2006}.

It measures how close $\omat{P}$ is to having identical
rows: one has $0\leq\{\omat{P}\}\leq 1$, with $\{\omat{P}\}=1$ iff
all rows of $\omat{P}$ are identical, and $\{\omat{P}\}>0$ iff
$\omat{P}$ is \emph{scrambling}, i.e., every pair of rows shares at
least one column with jointly positive entries.

The scrambling coefficient controls how much a single averaging step
can shrink the spread of an opinion vector.

\begin{lemma}\label{lemma.prelim.contraction}
Let $\omat{P}$ be a row-stochastic matrix of order $N$ and
$\ovec{x}\in\reals^N$. Writing
$d(\ovec{y})=\max_i\ovec{y}_i-\min_i\ovec{y}_i$, one has
$d(\omat{P}\ovec{x})\leq(1-\{\omat{P}\})\,d(\ovec{x})$~\cite{seneta2006}.
\end{lemma}

The sequence $\{\omat{P}_n\}_{n\in\nats}$ is \emph{weakly ergodic}
iff, for every $s\geq 0$ and all $1\leq i,i',k\leq N$,
\[
\lim_{n\to\infty}
\bigl((\omat{H}_{s,n})_{i,k}-(\omat{H}_{s,n})_{i',k}\bigr)=0.
\]
In words, weak ergodicity means that, regardless of the starting
time $s$, the rows of the cumulative product become asymptotically
equal: the chain progressively forgets its initial state. In
particular, it yields consensus (Lemma~\ref{lemma.proofs.ergcon}), since
$\ovec{x}_a^t-\ovec{x}_b^t
=\sum_k((\omat{H}_{0,t})_{a,k}-(\omat{H}_{0,t})_{b,k})\,
\ovec{x}_k^0\to 0$ whenever the rows of $\omat{H}_{0,t}$ converge to
each other.

Some of the consensus results in this paper are obtained via the following
classical criterion for weak ergodicity.

\begin{proposition}[Hajnal~\cite{Hajnal1958}]
\label{pro.prelim.ergodic}
A sequence $\{\omat{P}_n\}_{n\in\nats}$ of stochastic matrices is weakly
ergodic iff there exists a subdivision
$0=s_0<s_1<s_2<\cdots$ of $\nats$ such that
\[
\sum_{j=0}^\infty
\bigl\{\omat{H}_{s_j,\,s_{j+1}-s_j}\bigr\}=\infty.
\]
\end{proposition}

Its proof uses only that $\tau_{\mathrm{Dob}}\leq 1$ and
\[
\tau_{\mathrm{Dob}}(\omat{P}\omat{Q})\leq\tau_{\mathrm{Dob}}(\omat{P})\,\tau_{\mathrm{Dob}}(\omat{Q})
\]
for all stochastic $\omat{P},\omat{Q}$, so it holds for products taken in
either order, in particular for the products $\omat{H}_{s,n}$ above.

Thus, to establish consensus in our framework, it suffices to exhibit
a subdivision $0=s_0<s_1<\cdots$ over whose blocks the cumulative transition
matrices have scrambling coefficients bounded away from zero.

\subsection{Matrix Analysis}

\subsubsection{Stochastic Matrices}

\begin{lemma}[\cite{Meyer2000}]\label{lemma.proofs.stochprod}
    Let $\omat{A}$, $\omat{B}$ be row stochastic matrices of order $N$. The matrix $\omat{AB}$ is also row stochastic.
\end{lemma}

\subsubsection{Matrix Norms}

\begin{definition}[\cite{Meyer2000}]\label{def.proofs.norms}
A function $\norm{\cdot}$ assigning a real number to every real matrix is a
\emph{matrix norm} if, for all $N,M,L\in\nats_{>0}$,
$\omat{A},\omat{B}\in\reals^{N\times M}$, $\omat{C}\in\reals^{M\times L}$, and
$\alpha\in\reals$:

\begin{itemize}
    \item $\norm{\omat{A}} \geq 0$ and $\norm{\omat{A}} = 0 \iff \omat{A} = 0$.
    \item $\norm{\alpha\omat{A}} = \abs{\alpha}\norm{\omat{A}}$.
    \item $\norm{\omat{A} + \omat{B}} \leq \norm{\omat{A}} + \norm{\omat{B}}$.
    \item $\norm{\omat{A}\omat{C}} \leq \norm{\omat{A}}\norm{\omat{C}}$.
\end{itemize}
\end{definition}

\begin{lemma}[\cite{Meyer2000}]
    The function $\norminf{\cdot}$ defined, for $\omat{A}  \in \reals^{N \times M}$, by

    \begin{align*}
        \norminf{\omat{A}} &= \max_{1 \leq i \leq N} \sum^{M}_{j = 1} \abs{\omat{A}_{i,j}},
    \end{align*}

    is a matrix norm, the \emph{maximum row sum norm}.
\end{lemma}

The above results and definitions are standard in the matrix analysis literature \cite{Meyer2000}.

\section{Proofs}
\label{sec.proofs}

Let us begin this section with a property of interest for us.

\begin{lemma}\label{lemma.proofs.transstobou}
    Let $\epsilon \in \reals_{>0}$, $\omat{A}$ and $\omat{B}$ be row stochastic matrices of order $N$. If there exists $1 \leq j \leq N$, such that for all
    $1 \leq i \leq N$, $\omat{B}_{i,j} \geq \epsilon$, then for all $1 \leq i \leq N$, $(\omat{AB})_{i,j} \geq \epsilon$.
\end{lemma}

\begin{proof}
    \begin{align*}
        (\omat{AB})_{i,j} &=  \sum^{N}_{k = 1} \omat{A}_{i,k}\omat{B}_{k,j},\\
        &\geq \sum^{N}_{k = 1} \omat{A}_{i,k}\epsilon,\\
        &= \epsilon\sum^{N}_{k = 1} \omat{A}_{i,k},\\
        &= \epsilon.
    \end{align*}
\end{proof}

\subsection{Proof of Lemma \ref{lemma.prelim.contraction}}

\begin{proof}
For rows $i,k$, let $S=\{j\mid p_{i,j}>p_{k,j}\}$. Since both rows
sum to $1$,
\begin{align*}
\sum_{j\in S}(p_{i,j}-p_{k,j})
&=\sum_{j\notin S}(p_{k,j}-p_{i,j})\\
&=1-\sum_j\min(p_{i,j},p_{k,j})\leq 1-\{\omat{P}\}.
\end{align*}
Hence
\begin{align*}
(\omat{P}\ovec{x})_i-(\omat{P}\ovec{x})_k
&=\sum_{j\in S}(p_{i,j}-p_{k,j})\ovec{x}_j
-\sum_{j\notin S}(p_{k,j}-p_{i,j})\ovec{x}_j\\
&\leq(1-\{\omat{P}\})\bigl(\max_j\ovec{x}_j-\min_j\ovec{x}_j\bigr).
\end{align*}
Taking the maximum over $i,k$ yields the claim.
\end{proof}

\subsection{Dissensus under Strong Fairness (Remark~\ref{rem:counter-example})}

\begin{lemma}[Dissensus under strong fairness]\label{lem:fading-dissensus}
Let $M$ be the AGOTS of Example~\ref{ex.running-example} with
$\ovec{x}^0=(0.2,0.4,0.9)$, and let $\pi$ be the run generated by
$(\sigma^{\mathsf g}_\star,M)$, where $\sigma^{\mathsf g}_\star$ is the gossip scheduler of
Remark~\ref{rem:counter-example}, whose activation sequence is
$w=w_1\cdot w_2\cdots$ with $w_n=(1,2)^n\,(2,1)\,(3,2)^n\,(2,3)$,
block $w_n$ occupying $\coint{t_n}{t_{n+1}}$, $t_1=0$ and
$t_{n+1}=t_n+2n+2$. Then:
\begin{itemize}
\item[1.] For every $t\in\nats$,
  $\ovec{x}^t_1\leq\ovec{x}^t_2\leq\ovec{x}^t_3$; the sequence
  $\ovec{x}^t_1$ is nondecreasing and $\ovec{x}^t_3$ is
  nonincreasing in $t$, so the limits
  $L_1=\lim_{t\to\infty}\ovec{x}^t_1$ and
  $L_3=\lim_{t\to\infty}\ovec{x}^t_3$ exist.
\item[2.] $L_3-L_1\geq
  (\ovec{x}^0_3-\ovec{x}^0_1)\prod_{n\geq 1}
  \bigl(1-(\tfrac34)^n\bigr)>0.01$.
\item[3.] $\liminf_{t\to\infty}\ovec{x}^t_2=L_1$ and
  $\limsup_{t\to\infty}\ovec{x}^t_2=L_3$; in particular
  $\ovec{x}^t_2$ does not converge.
\end{itemize}
Consequently, the run $\pi$ does not converge to consensus.
\end{lemma}

\begin{proof}
Throughout, recall the gossip updates induced by $G$: activating
$(1,2)$ sets
$\ovec{x}_2\leftarrow\tfrac34\ovec{x}_2+\tfrac14\ovec{x}_1$;
activating $(3,2)$ sets
$\ovec{x}_2\leftarrow\tfrac34\ovec{x}_2+\tfrac14\ovec{x}_3$;
activating $(2,1)$ sets
$\ovec{x}_1\leftarrow\tfrac12\ovec{x}_1+\tfrac12\ovec{x}_2$;
activating $(2,3)$ sets
$\ovec{x}_3\leftarrow\tfrac12\ovec{x}_3+\tfrac12\ovec{x}_2$.

\textbf{Item 1.} The ordering
$\ovec{x}_1\leq\ovec{x}_2\leq\ovec{x}_3$ holds at $t=0$ and is
preserved by each of the four updates: each one replaces a single
coordinate by a convex combination of that coordinate and one of
its neighbours in the ordering, which cannot move it past either
neighbour. Agent~$1$ changes only at $(2,1)$ steps, where
$\ovec{x}_1\leftarrow\tfrac12\ovec{x}_1+\tfrac12\ovec{x}_2\geq
\ovec{x}_1$ by the ordering; hence $\ovec{x}^t_1$ is
nondecreasing. Symmetrically $\ovec{x}^t_3$ is nonincreasing.
Both are bounded, so $L_1$ and $L_3$ exist, and $L_1\leq L_3$ by
the ordering.

\textbf{Item 2.} Let $g_n=\ovec{x}^{t_n}_3-\ovec{x}^{t_n}_1$.
Within block $w_n$, agent~$1$ is updated exactly once, at the
$(2,1)$ step following the phase $(1,2)^n$. During that phase
agents $1$ and $3$ are unchanged and
$\ovec{x}_2\leftarrow\tfrac34\ovec{x}_2+\tfrac14\ovec{x}_1$ is
applied $n$ times, so at the $(2,1)$ step
$\ovec{x}_2=(\tfrac34)^n\ovec{x}^{t_n}_2+
\bigl(1-(\tfrac34)^n\bigr)\ovec{x}^{t_n}_1$. The resulting
increase of $\ovec{x}_1$ is therefore
\[
\tfrac12(\tfrac34)^n\bigl(\ovec{x}^{t_n}_2-\ovec{x}^{t_n}_1\bigr)
\leq\tfrac12(\tfrac34)^n g_n,
\]
using $\ovec{x}^{t_n}_2\leq\ovec{x}^{t_n}_3$. Symmetrically, the
decrease of $\ovec{x}_3$ at the $(2,3)$ step is at most
$\tfrac12(\tfrac34)^n g_n$. Hence
\[
g_{n+1}\geq g_n\bigl(1-(\tfrac34)^n\bigr),
\qquad\text{so}\qquad
L_3-L_1=\lim_{n\to\infty}g_n\geq
g_1\prod_{n\geq 1}\bigl(1-(\tfrac34)^n\bigr).
\]
The product is strictly positive because
$\sum_{n\geq 1}(\tfrac34)^n<\infty$. Concretely, by the
Weierstrass inequality
$\prod_{n>10}(1-(\tfrac34)^n)\geq 1-\sum_{n>10}(\tfrac34)^n
=1-4(\tfrac34)^{11}>0.83$, and direct evaluation of the first ten
factors gives $\prod_{n=1}^{10}(1-(\tfrac34)^n)>0.0184$, so
$\prod_{n\geq 1}(1-(\tfrac34)^n)>0.0152$ and
$L_3-L_1>0.7\times 0.0152>0.01$.

\textbf{Item 3.} Let $u_n=t_n+n$ be the time just after the phase
$(1,2)^n$. By the computation above,
$0\leq\ovec{x}^{u_n}_2-\ovec{x}^{t_n}_1=
(\tfrac34)^n\bigl(\ovec{x}^{t_n}_2-\ovec{x}^{t_n}_1\bigr)\leq
(\tfrac34)^n g_1\to 0$, and $\ovec{x}^{t_n}_1\to L_1$, so
$\ovec{x}^{u_n}_2\to L_1$. Since $\ovec{x}^t_2\geq\ovec{x}^t_1$
for all $t$ and $\ovec{x}^t_1\to L_1$, it follows that
$\liminf_t\ovec{x}^t_2=L_1$. The symmetric argument at the times
$v_n=t_n+2n+1$, just after the phase $(3,2)^n$, gives
$\limsup_t\ovec{x}^t_2=L_3$.

Finally, by Item~2, $L_1\neq L_3$: agents $1$ and $3$ converge to
distinct values (and agent~$2$ does not converge), so $\pi$ does
not converge to consensus.
\end{proof}

\noindent The proof of Items 1 and 2 uses only the ordering
$\ovec{x}^0_1\leq\ovec{x}^0_2\leq\ovec{x}^0_3$, so $L_1<L_3$ from every
such $\ovec{x}^0$ with $\ovec{x}^0_1<\ovec{x}^0_3$, e.g., from $(0,0,1)$;
replacing every opinion $x$ by $1-x$, which commutes with averaging,
gives $L_1>L_3$ from $(1,0,0)$. From every $\ovec{x}^0$, agents $1$
and $3$ change by at most $\tfrac12(\tfrac34)^n$ on
$\coint{t_n}{t_{n+1}}$ (Example~\ref{ex:bounded-influence}(2)), so
$L_1$ and $L_3$ exist, and they are linear in $\ovec{x}^0$, as
$\sigma^{\mathsf g}_\star$ ignores opinions. From
$\ovec{x}^0=(1-\lambda,0,\lambda)$, $L_1-L_3$ thus varies linearly with
$\lambda$, from positive at $\lambda=0$ to negative at $\lambda=1$, so
it vanishes for exactly one $\lambda\in(0,1)$, numerically
$\lambda\approx0.436$; from that initial state the run converges to
consensus (to ${\approx}\,0.310$) by
Theorem~\ref{thm.consensus.agreement}.

\subsection{Proof of Theorem \ref{thm.consensus.souragree}}

Let $M$ be an $N$-agent AGOTS and $\pi$ a run of $M$ with $\GraphSeq(\pi) = \{G^t = (A, E, I^t)\}_{t \in \nats}$.

\textbf{Hypothesis:}
\begin{itemize}
    \item[1.] There exists $I_{\min} \in (0,1]$ such that for all
        $t' \in \nats$ and $(j,i) \in E$, $I^{t'}_{j,i} \geq I_{\min}$.
    \item[2.] Every source SCC of $(A,E)$ contains an agent with a
        self-loop.
\end{itemize}

\textbf{Conclusion:} The run $\pi$ converges to consensus iff the agents of the union of all source SCCs of $(A,E)$ converge to consensus.

Our proof is organized as follows. We will apply Theorem \ref{thm.consensus.agreement} to prove our thesis. To do this, we need to prove that the agents of the source SCCs form a $(T,\epsilon)$-generating set for some time partition $T$ and $\epsilon \in \reals_{>0}$. The strategy is to show that each agent in the non-source strongly connected components is influenced by some agent in the sources.

\begin{lemma}\label{lemma.proofs.broloweps}
    Let $I_{\min} \in (0,1]$, $b,a \in A$, $M$ be an AGOTS, $\pi$ be a run of $M$, $\GraphSeq(\pi) =  \left\{G^t = (A, E, I^t)\right\}_{t \in \nats}$, and $\coint{u}{u + N}$ be a non-empty time interval. If for all $t' \in \nats$ and $(j,i) \in E$, $I^{t'}_{j,i} \geq I_{\min}$, and $\infcomm{b}{a}{u}{u + N}$, then $\infcommeps{b}{a}{u}{u + N}{\epsilon}$, with $\epsilon = (I_{\min})^{N}$.
\end{lemma}

\begin{proof}
    By Definition \ref{def.consensus.epsboundinf}, we need to prove $\infcomm{b}{a}{u}{u + N}$ (holds by hypothesis), and $\matinf{u}{u + N}_{a,b} \geq \epsilon$, with $\epsilon = (I_{\min})^{N}$. By Definition \ref{def.consensus.matinf}

    \begin{align*}
        \matinf{u}{u + N}_{a,b} &= \left(\omat{A}^{u + N - 1}\cdots\omat{A}^{u}\right)_{a,b},
    \end{align*}

    by definition of matrix product

    \begin{align*}
        \matinf{u}{u + N}_{a,b} &= \sum^{N}_{j_{1} = 1}\ldots\sum^{N}_{j_{N - 1} = 1} \omat{A}^{u + N - 1}_{a,j_{N - 1}}\cdots\omat{A}^{u}_{j_{1},b},
    \end{align*}

    since it is the sum of non-negative terms, it is lower bounded by every particular term. By hypothesis, there exists a time-ordered path $(a_0,a_1),\allowbreak\ldots,\allowbreak(a_{N - 1},a_{N})$ over $\coint{u}{u+N}$, such that $a_0 = b$ and $a_N = a$. Since for all $(j,i) \in E$ and $t' \in \nats$, $I^{t'}_{j,i} \geq I_{\min}$, then for all $1 \leq n \leq N - 1$, we can choose $j_{n} = a_{n}$, then

    \begin{align*}
        \matinf{u}{u + N}_{a,b} &\geq \omat{A}^{u + N - 1}_{a,a_{N - 1}}\cdots\omat{A}^{u}_{a_{1},b},\\
                                  &= I^{u + N - 1}_{a_{N - 1},a}\cdots I^{u}_{b,a_{1}},\\
                                  &\geq I_{\min}\cdots I_{\min},\\
                                  &= (I_{\min})^{N}.
    \end{align*}

    Finally, the existence of the time-ordered path from $b$ to $a$ over $\coint{u}{u+N}$, and the lower bound for the influences implies the $\epsilon$-bounded influence of $b$ over $a$.
\end{proof}

\begin{lemma}\label{lemma.proofs.strcompcomm}
    Let $I_{\min} \in (0,1]$, $M$ be an AGOTS, $\pi$ be a run of $M$, $\GraphSeq(\pi) =  \left\{G^t = (A, E, I^t)\right\}_{t \in \nats}$, and $\coint{u}{u + N}$ be a non-empty time interval. If for all $t' \in \nats$ and $(j,i) \in E$, $I^{t'}_{j,i} \geq I_{\min}$, and for every source SCC $S=(A_S,E_S)$ of $(A,E)$, there exists an agent $b_{s}\in A_S$, such that $(b_s,b_s) \in E$, then for all $a \in A$, there exist a source SCC $\bar{S}$ and an agent $b_{\bar{s}}\in A_{\bar{S}}$, such that $\infcommeps{b_{\bar{s}}}{a}{u}{u + N}{\epsilon}$, for $\epsilon = (I_{\min})^{N}$.
\end{lemma}

\begin{proof}
    Let $a \in A$. If $a$ belongs to a source SCC $S$, then there exists a path of edges from agent $b_s$ to agent $a$; let $b_s=b_0,b_1,\ldots,b_{r_a}=a$ be the agents of a shortest one, so $r_a\leq N-1$. Since $(b_s,b_s) \in E$, we can extend this path by adding $N - r_a$ edges of this form to complete the necessary number of edges, i.e. we have $(a_0,a_1),\allowbreak\ldots,\allowbreak(a_{N - r_a - 1},a_{N - r_a}),\allowbreak\ldots,\allowbreak(a_{N - 1},a_N)$, where $a_{n} = b_s$, for $0 \leq n < N - r_a$ and $a_{n} = b_{n - (N - r_a)}$, for $N - r_a \leq n \leq N$. Then $\infcomm{b_s}{a}{u}{u + N}$. By Lemma \ref{lemma.proofs.broloweps}, $\infcommeps{b_s}{a}{u}{u + N}{\epsilon}$, with $\epsilon = (I_{\min})^{N}$.

    On the other hand, if $a$ does not belong to a source SCC, then there exist a source SCC $S = (A_S,E_S)$, an agent $b \in A_S$, and a path of edges from agent $b$ to agent $a$. Let $b_s \in A_S$, such that $(b_s,b_s) \in E$. Since $b_s$ and $b$ belong to the same SCC, a path from $b_s$ to $b$ followed by the path from $b$ to $a$ is a path from $b_s$ to $a$; let $r_a\leq N-1$ be the length of a shortest path from $b_s$ to $a$. Extending this path to $N$ edges using the self-loops $(b_s,b_s)$ as done before, we can apply Lemma \ref{lemma.proofs.broloweps} and obtain $\infcommeps{b_s}{a}{u}{u + N}{\epsilon}$, with $\epsilon = (I_{\min})^{N}$.
\end{proof}

Let $\mathcal{S}$ be the set of source SCCs of $(A,E)$. By Lemma \ref{lemma.proofs.strcompcomm}, applied to $\coint{nN}{(n+1)N}$, for all $n\in\nats$ and $a \in A$ there exist a source SCC $S$ and $b \in A_S$ such that $\infcommeps{b}{a}{nN}{(n+1)N}{\epsilon}$, with $\epsilon = (I_{\min})^{N}$. Then $F^{\pi} = \bigcup_{S \in \mathcal{S}} A_S \subseteq A$ is a $(T,\epsilon)$-generating set, with $T = \left\{nN\right\}_{n \in \nats}$ and $\epsilon = (I_{\min})^{N}$. By Theorem \ref{thm.consensus.agreement}, the run $\pi$ converges to consensus iff the agents $F^{\pi}$ converge to consensus.

\subsection{Details for Example~\ref{ex:genset}}
\label{app.genset}

All $\beta_{a,b}$ equal one function $\beta$, since all $\delta_{a,b}$ equal $\delta$.
Write $r(z)=(1+\delta-|z|)/(1+\delta)\in[\rho,1]$ for $|z|\leq1$, so an
active non-self edge $(b,a)$ has weight
$I_{b,a}\,r(\ovec{x}_b-\ovec{x}_a)\geq\rho I_{b,a}$ (weight $I_{b,a}$ when
$\ovec{x}_b=\ovec{x}_a$). The self-influence of agent $1$ is at least
$1-I_{2,1}=1/2$, that of agent $5$ is at least
$1-(0.25+0.25+0.2)=3/10$, and likewise for $3$ and $6$. Agent $2$ is \emph{idle},
with self-influence $1$, whenever $(1,2)$, its only in-edge, is inactive; likewise
for $4$. A time-ordered path \emph{waits} at an agent when it uses that agent's
self-loop, and \emph{crosses} the non-self edges it uses.

\textbf{Generating set.} Let $J=\coint{2Kn}{2Kn+2K}$, with halves $J_1$
and $J_2$ of $K$ steps each; each half contains both pairs, $(1,5)$ or
$(3,5)$, and $(2,6)$ or $(4,6)$. The following time-ordered paths lie in
$J$. A path crossing $e\leq2$ edges waits $2K-e$ steps, each at an
agent $1,3,5,6$ (factor at least $3/10$) or at an idle agent $2$ or $4$
(factor $1$); the edges crossed have weight at least $\rho$ for
$(1,2),(3,4)$ and $\rho/4$ for $(1,5),(3,5),(2,6),(4,6)$. So each path
carries cumulative influence at least $(\rho^2/4)(3/10)^{2K}$. Agent $1$ reaches itself by
waiting. For agent $2$, let $\tau$ be the last activation of the pair in
$J$: $1$ waits until $\tau$, crosses $(1,2)$, and $2$ is idle afterwards.
For agent $5$, take an activation $s\in J_1$ of some $(g,5)$ with
$g\in\{1,3\}$: $g$ waits until $s$ and crosses, and $5$ waits. For
agent $6$, take an activation $s\in J_2$ of, say, $(2,6)$, and the last
activation $\tau<s$ of $(1,2)$, which exists since $J_1$ contains one:
$1$ waits until $\tau$ and crosses $(1,2)$, $2$ is idle until $s$ and
crosses $(2,6)$, and $6$ waits. Agents $3$ and $4$, and the case
$(4,6)$, are symmetric.

\textbf{Generators.} With the pair active and $z=\ovec{x}_2-\ovec{x}_1$,
$\ovec{x}_1'=\ovec{x}_1+I_{2,1}\beta(z)=\ovec{x}_1+\beta(z)/2$ and
$\ovec{x}_2'=\ovec{x}_2+I_{1,2}\beta(-z)=\ovec{x}_2-\beta(z)$, as $\beta$ is
odd and $\delta_{1,2}=\delta_{2,1}$. Thus
$2\ovec{x}_1'+\ovec{x}_2'=2\ovec{x}_1+\ovec{x}_2$, and
$z'=z-\tfrac32\beta(z)=z\,(1-\tfrac32 r(z))$ with
$|1-\tfrac32 r(z)|\leq\max(1/2,1-3\rho/2)<1$. The pair is active in every
$K$ steps, so $z\to0$, and $\ovec{x}_1=(L-z)/3$ and
$\ovec{x}_2=(L+2z)/3$, with $L=2\ovec{x}^0_1+\ovec{x}^0_2$, converge to
$L/3$.

\textbf{Theorem~\ref{thm.consensus.souragree} after coarsening.} Given a time
partition $\{t_n\}_{n\in\nats}$, the \emph{coarsened run} has states
$\ovec{x}^{t_n}$ and, at step $n$, the influence graph $G_n$ with
$I_n(b,a)=\matinf{t_n}{t_{n+1}}_{a,b}$; we call the intervals
$\coint{t_n}{t_{n+1}}$ its \emph{blocks}. Let
$(6,5)$ be active exactly at the times $2^j$, $j\geq0$, and consider the blocks
$\coint{u}{v}$ of any time partition. Only paths crossing $(6,5)$ carry
the opinion of $6$ to $5$, so $\matinf{u}{v}_{5,6}=0$ if the block
contains no $2^j$, and $\matinf{u}{v}_{5,6}>0$ otherwise. The sources
$1,2,3,4$ receive no influence from $5$ and $6$, while each of $5$ and
$6$ gives total weight at least $\kappa=(\rho^2/4)(3/10)^{K-1}$ to the
sources over every $K$ consecutive steps: $5$ through some $(g,5)$,
$g\in\{1,3\}$, and $6$ through $(2,6)$ or $(4,6)$ at some $s$, preceded
by the last activation of the corresponding pair before $s$ in the
window or, if there is none, by that pair's second agent idle from the
window start. Hence the
block of $\matinf{u}{v}$ with rows and columns $5,6$ is the product of the
corresponding blocks over consecutive windows of $K$ steps and a shorter
remainder, whose row sums are at most $1-\kappa$ and $1$, respectively, so
$\max(\matinf{u}{v}_{5,6},\matinf{u}{v}_{6,6})\leq(1-\kappa)^{\lfloor(v-u)/K\rfloor}$.
If infinitely many blocks contain no $2^j$, the edge sets of the
coarsened run are not fixed, since infinitely many others contain one.
Otherwise every block from some $u_0$ on contains some $2^j$; for every $q$ at most
$q+1$ of them meet $\coint{u_0}{2^q}$, so their lengths are unbounded
and the entries $\matinf{u}{v}_{5,6}$ have no positive lower bound.
Either way, the coarsened run violates the hypotheses of
Theorem~\ref{thm.consensus.souragree}.

\subsection{Proof of Theorem \ref{thm.consensus.concepsbroad}}

Let $\epsilon \in \reals_{>0}$, $\timepart{T}{t}{n}$ be a time partition, $M$ be an AGOTS and $\pi$ be a run of $M$.

\textbf{Hypothesis:} For all $n \in \nats$, $\broadag{t_n}{t_{n+1}}{\epsilon}{\pi} \neq \emptyset$.

\textbf{Conclusion:} The run $\pi$ converges to consensus.

Our proof is organized as follows. First, we use the definition of weak ergodicity to prove that if the sequence $\{\omat{A}^t\}_{t\in\nats}$ is weakly ergodic, then the run $\pi$ converges to consensus. Then, we prove that the existence of an $\epsilon$-broadcast agent on a non-empty time interval $\coint{u}{v}$ for a run $\pi$ implies that there exists a column of the matrix $\matinf{u}{v}$ whose entries are all at least $\epsilon$. Finally, we prove that the existence of this positive column implies that the sequence $\{\omat{A}^t\}_{t\in\nats}$ is weakly ergodic applying the Proposition \ref{pro.prelim.ergodic}, in consequence, the run $\pi$ converges to consensus.

\begin{lemma}\label{lemma.proofs.ergcon}
    Let $M = (\ovec{x}^{0},\mu_{N})$ be an AGOTS, $\pi$ be a run of $M$. If $\{\omat{A}^t\}_{t\in\nats}$ is weakly ergodic, then the run $\pi$ converges to consensus.
\end{lemma}

\begin{proof}
    Assume that $\{\omat{A}^t\}_{t\in\nats}$ is weakly ergodic. In particular ($s=0$, with $\omat{H}_{0,t}=\matinf{0}{t}$), for all $i,i^{'},j = 1,\ldots, N$

    \begin{align*}
        \lim_{t \to \infty} \abs{\matinf{0}{t}_{i,j} - \matinf{0}{t}_{i',j}} &= 0.
    \end{align*}

    Let $a$, $b \in A$. By Definition of AGOTS, we have

    \begin{align*}
        \abs{\ovec{x}^{t}_a - \ovec{x}^{t}_b} &= \abs{\sum^{N}_{k = 1}(\matinf{0}{t}_{a,k} - \matinf{0}{t}_{b,k})\ovec{x}^{0}_{k}},\\
                                              &\leq \sum^{N}_{k = 1}\abs{(\matinf{0}{t}_{a,k} - \matinf{0}{t}_{b,k})\ovec{x}^{0}_{k}},\\
                                              &\leq \sum^{N}_{k = 1}\abs{(\matinf{0}{t}_{a,k} - \matinf{0}{t}_{b,k})},\\
    \end{align*}

    since every opinion state $\ovec{x}$ has non-negative and bounded by $1$ entries. The upper bound tends to $0$, when $t$ tends to $\infty$, since the sum is finite and each term converges to zero (by definition of weak ergodicity), then the difference of opinions between each pair of agents tends to $0$.

    Now, we will prove that each opinion converges to the same value $v \in \left[0,1\right]$. First, note that $\left[0,1\right]$ is a closed set, i.e. the limit of every converging sequence of elements of the set is in the set.

    Since $\matinf{u}{w}$ is row stochastic for every non-empty time interval $\coint{u}{w}$, each coordinate of the opinion state $\ovec{x}^{w} = \matinf{u}{w}\ovec{x}^{u}$ is a weighted average of the coordinates of $\ovec{x}^{u}$; then, the sequences contained in the closed interval $\left[0,1\right]$, $x_{t} =  \min_{1 \leq i \leq N} \ovec{x}^{t}_{i}$ is bounded and not decreasing and $y_{t} =  \max_{1 \leq i \leq N} \ovec{x}^{t}_{i}$ is bounded and not increasing. It implies that both converge, moreover, since for all $a$, $b \in A$, $\abs{\ovec{x}^{t}_a - \ovec{x}^{t}_b} \to 0$, when $t \to \infty$, then the two sequences converge to the same value $v \in \left[0,1\right]$. By definition, the run $\pi$ converges to consensus.
\end{proof}

\begin{lemma}\label{lemma.proofs.broadscr}
Let $\epsilon \in \reals_{>0}$, $\coint{u}{v}$ be a non-empty time interval, $M$ be an AGOTS, $\pi$ be a run of $M$, and $\matinf{u}{v}$ be the cumulative influence matrix of $\pi$ on $\coint{u}{v}$. If $\broadag{u}{v}{\epsilon}{\pi} \neq \emptyset$, then $\left\{\matinf{u}{v}\right\} \geq \epsilon$.
\end{lemma}

\begin{proof}
By Definition \ref{def.consensus.broadcast}, if $a$ is an $\epsilon$-broadcast agent, then for all $1 \leq i \leq N$, $\matinf{u}{v}_{i,a} \geq \epsilon$. Hence, for all $1 \leq i,i' \leq N$,

\begin{align*}
\left\{\matinf{u}{v}\right\} &= \min_{i,i'}\sum_{j} \min(\matinf{u}{v}_{i,j},\matinf{u}{v}_{i',j}),\\
    &\geq \min_{i,i'} \min(\matinf{u}{v}_{i,a},\matinf{u}{v}_{i',a})\\
    &\geq \epsilon.
\end{align*}

Since all terms are non-negative, the sum is at least any individual term, and the sum includes the term corresponding to $j = a$. Taking the minimum over all $i,i'$ yields the result.
\end{proof}

From the previous lemma, it follows immediately that the existence of a time partition $\timepart{T}{t}{n}$ such that for all $n \in \nats$, $\broadag{t_n}{t_{n + 1}}{\epsilon}{\pi} \neq \emptyset$ implies that the series
\[
\sum^{\infty}_{n = 0} \left\{\matinf{t_n}{t_{n + 1}}\right\}
\]
diverges, since
\begin{align*}
\sum^{\infty}_{n = 0}\left\{\matinf{t_n}{t_{n + 1}}\right\}
&\geq \sum^{\infty}_{n = 0} \epsilon \\
&= \epsilon \sum^{\infty}_{n = 0} 1.
\end{align*}

Therefore, by Proposition \ref{pro.prelim.ergodic}, applied to the subdivision $t_0<t_1<\cdots$, preceded by $0$ if $t_0>0$, the sequence $\{\omat{A}^t\}_{t\in\nats}$ is weakly ergodic. By Lemma \ref{lemma.proofs.ergcon} the run $\pi$ converges to consensus.

\subsection{Proof of Theorem \ref{thm.consensus.censta}}

Let $I_{\min} \in (0,1]$, $M$ be an $N$-agent AGOTS, and $\pi$ be a run of $M$ and $\GraphSeq(\pi) = \left\{G^{t} = (A,E,I^{t})\right\}_{t \in \nats}$.

\textbf{Hypothesis:}
\begin{itemize}
    \item[1.] For all $t' \in \nats$ and $(j,i) \in E$, $I^{t'}_{j,i} \geq I_{\min}$.
    \item[2.] There exists $a \in A$, such that $(a,a) \in E$ and for all $i \in A$, there exists a path of edges from $a$ to $i$.
\end{itemize}

\textbf{Conclusion:} The run $\pi$ converges to consensus.

Our proof is organized as follows. First, we prove that the agent $a$ of the hypothesis is an $\epsilon$-broadcast agent for every time interval of the partition $T = \left\{nN\right\}_{n \in \nats}$, with $\epsilon = \left(I_{\min}\right)^{N}$. Then by Theorem \ref{thm.consensus.concepsbroad}, the run $\pi$ converges to consensus.

\begin{lemma}\label{lemma.proofs.iminbroad}
    Let $I_{\min} \in (0,1]$, $M$ be an AGOTS, $\pi$ be a run of $M$, $\GraphSeq(\pi) = \left\{G^{t} = (A,E,I^{t})\right\}_{t \in \nats}$, $a \in A$ and $\coint{u}{u + N}$ be a non empty time interval. If $(a,a)\in E$, for all $i \in A$ there exists a path of edges from $a$ to $i$, and for all $t' \in \nats$ and $(j,i) \in E$, $I^{t'}_{j,i} \geq I_{\min}$, then the agent $a$ is an $\epsilon$-broadcast agent on $\coint{u}{u + N}$ for the run $\pi$, with $\epsilon = (I_{\min})^{N}$.
\end{lemma}

\begin{proof}

    By Definition \ref{def.consensus.broadcast}, an agent $a \in A$ is a \emph{broadcast agent} for run $\pi$ on interval $\coint{u}{u + N}$ iff for all $i \in A$, $\infcomm{a}{i}{u}{u + N}$, i.e., there exists a sequence $(a_{0},a_1),\ldots(a_{N - 1},a_{N})$, such that for all $0 \leq n < N$, $(a_n, a_{n+1}) \in E$, $a_0 = a$ and $a_{N} = i$.

    The hypothesis guarantees that for every agent $i$ (including $a$), there exist $r_i \in \nats$ and a path $(b_0,b_1),\ldots (b_{r_i - 1},b_{r_i})$ of edges from $a$ to $i$; we take a shortest one, which is simple, so $r_i \leq N - 1$. Since $(a,a) \in E$, we can extend this path to build the sequence of edges $(a_0,a_1),\ldots (a_{N - r_i},a_{N - r_i + 1}),\ldots (a_{N - 1},a_N)$, where $a_k = a$, for all $0 \leq k < N - r_i$, and $a_k = b_{k - (N - r_i)}$, for all $N - r_i \leq k \leq N$. Then, $a$ is a broadcast agent for run $\pi$ on $\coint{u}{u + N}$. Now we will prove that $a$ is also an $\epsilon$-broadcast agent for run $\pi$ on $\coint{u}{u + N}$, with $\epsilon = (I_{\min})^{N}$.

    By Definition \ref{def.consensus.broadcast}, $a \in A$ is an $\epsilon$-broadcast agent for run $\pi$ on $\coint{u}{u + N}$, iff for all $i \in A$, $\matinf{u}{u + N}_{i,a} \geq \epsilon$. From Definition \ref{def.consensus.matinf} of the cumulative influence matrix, we have

    \begin{align*}
        \matinf{u}{u + N} &= \omat{A}^{u + N - 1}\cdots\omat{A}^{u},\\
    \end{align*}

    recall that by definition, the $(i,a)$-entry of the product is given by

    \begin{align*}
        \matinf{u}{u + N}_{i,a} = \sum^{N}_{k_1 = 1}\sum^{N}_{k_2 = 1}\ldots\sum^{N}_{k_{N - 1} = 1} \omat{A}^{u + N - 1}_{i,k_{N - 1}}\ldots \omat{A}^{u}_{k_1,a}.
    \end{align*}

    Since the sequence $(a,a_1),\ldots(a_{N - 1},i)$ exists for all $t' \in \nats$ (since the set of edges $E$ is time-invariant), for all $0 \leq n \leq N - 1$, we have $I^{u + n}_{a_{n},a_{n + 1}} > 0$, moreover, each one is greater or equal than $I_{\min}$. Since all terms in the sum are non-negative, the sum is lower bounded by any particular term, we can choose a particular assignment of variables $k_1 = a_1,\; \ldots,\; k_{N-1} = a_{N-1}$. Then

    \begin{align*}
        \matinf{u}{u + N}_{i,a} &\geq I^{N + u - 1}_{a_{N - 1},i}\ldots I^{u}_{a,a_1}\\
        &\geq I_{\min}\ldots I_{\min},\\
        &= (I_{\min})^{N}.
    \end{align*}

    Since this inequality holds for all $i \in A$, by Definition \ref{def.consensus.broadcast}, $a$ is an $\epsilon$-broadcast agent for run $\pi$ on $\coint{u}{u + N}$, with $\epsilon = (I_{\min})^{N}$.
\end{proof}

Consider the time partition $T = \left\{nN\right\}_{n \in \nats}$. By Lemma \ref{lemma.proofs.iminbroad}, for every $n \in \nats$, $a \in \broadag{nN}{(n + 1)N}{\epsilon}{\pi}$, with $\epsilon = (I_{\min})^{N} > 0$. By Theorem \ref{thm.consensus.concepsbroad}, the run $\pi$ converges to consensus.

\subsection{Proof of Corollary \ref{col.consensus.strcon}}

Let $I_{\min} \in (0,1]$, $M$ be an AGOTS, $\pi$ be a run of $M$ and $\GraphSeq(\pi) = \left\{G^{t} = (A,E,I^{t})\right\}_{t \in \nats}$.

\textbf{Hypothesis:}

\begin{itemize}
    \item[1.] There exists $a \in A$, such that $(a,a) \in E$.
    \item[2.] For all $t' \in \nats$ and $(j,i) \in E$, $I^{t'}_{j,i} \geq I_{\min}$.
    \item[3.] The graph $(A,E)$ is strongly connected.
\end{itemize}

\textbf{Conclusion:} The run $\pi$ converges to consensus.

The proof of this corollary follows immediately from Theorem \ref{thm.consensus.censta}. Since the graph $(A,E)$ is strongly connected, for every pair of agents $(j,i)$, there exists a path of edges from $j$ to $i$. In particular, for all $i \in A$, there exists a path from $a$ to $i$.

Moreover, by hypothesis, $(a,a) \in E$ and for all $t' \in \nats$ and $(j,i) \in E$, $I^{t'}_{j,i} \geq I_{\min} > 0$. Therefore, all the hypotheses of Theorem \ref{thm.consensus.censta} are satisfied, and the run $\pi$ converges to consensus.

\subsection{Proof of Corollary~\ref{cor.consensus.degroot}}

Let $G=(A,E,I)\in\GraphSet$ and let $\pi$ be a classical DeGroot run over $G$.

\textbf{Hypothesis:}
\begin{itemize}
\item[1.] $(A,E)$ is strongly connected.
\item[2.] $(A,E)$ is aperiodic.
\end{itemize}

\textbf{Conclusion:} The run $\pi$ converges to consensus.

\begin{proof}
Since $\pi$ is generated by the constant scheduler returning $G$,
the graph sequence is $G^t=G$ for every $t\in\nats$, and the
cumulative influence over any interval $[u,v)$ equals $(\omat{A})^{v-u}$, where
$\omat{A}_{a,b}=I_{b,a}$.

By strong connectivity and aperiodicity of $(A,E)$, the matrix
$\omat{A}$ is irreducible and aperiodic, hence primitive. By the Perron-Frobenius theorem~\cite{Meyer2000},
there exists $k\in\nats_{>0}$ such that all entries of $(\omat{A})^k$ are
positive. Let $\epsilon=\min_{i,j}((\omat{A})^k)_{i,j}>0$.

Consider the time partition $T=\{nk\}_{n\in\nats}$. For every
$n\in\nats$ and every $a\in A$, agent $a$ is an
$\epsilon$-broadcast agent on $[nk,(n+1)k)$, since
$\matinf{nk}{(n+1)k}_{i,a}=((\omat{A})^k)_{i,a}\geq\epsilon$ for all $i\in A$.
By Theorem~\ref{thm.consensus.concepsbroad}, $\pi$ converges to
consensus.
\end{proof}

\subsection{Proof of Theorem \ref{thm.consensus.convbouint}}

Let $\Delta \in \nats_{>0}$, $I_{\min} \in (0,1]$, $\timepart{T}{t}{n}$ be a time partition, $M$ be an AGOTS and $\pi$ be a run of $M$.

\textbf{Hypothesis:}

\begin{itemize}
    \item[1.] For all $t' \in \nats$ and $(j,i) \in E^{t'}$, $I^{t'}_{j,i} \geq I_{\min}$.
    \item[2.] For all $n \in \nats$, $t_{n} < t_n + \Delta \leq t_{n + 1}$.
    \item[3.] For all $n \in \nats$, $\broadag{t_n}{t_n + \Delta}{}{\pi} \neq \emptyset$.
\end{itemize}

\textbf{Conclusion:} The run $\pi$ converges to consensus.

The proof is organized as follows. First we prove that the hypothesis implies that $\broadag{t_n}{t_n + \Delta}{\epsilon}{\pi} \neq \emptyset$, with $\epsilon = (I_{\min})^{\Delta}$. Then we prove that $\broadag{t_n}{t_n + \Delta}{\epsilon}{\pi} \neq \emptyset \implies \broadag{t_n}{t_{n + 1}}{\epsilon}{\pi} \neq \emptyset$ by using Lemma \ref{lemma.proofs.transstobou}. Finally, we use Theorem \ref{thm.consensus.concepsbroad} to prove that run $\pi$ converges to consensus.

\begin{lemma}\label{lemma.proofs.broadespbroad}
    Let $I_{\min} \in (0,1]$, $\coint{u}{v}$ be a non empty time interval, $M$ be an AGOTS and $\pi$ be a run of $M$. If for all $t' \in \nats$ and $(j,i) \in E^{t'}$, $I^{t'}_{j,i} \geq I_{\min}$, and $\broadag{u}{v}{}{\pi} \neq \emptyset$, then $\broadag{u}{v}{\epsilon}{\pi} \neq \emptyset$, with $\epsilon = (I_{\min})^{v - u}$.
\end{lemma}

\begin{proof}
    By Definition \ref{def.consensus.broadcast}, an agent $a \in A$ is a \emph{broadcast agent} for run $\pi$ on interval $\coint{u}{v}$ iff for all $i \in A$, $\infcomm{a}{i}{u}{v}$, i.e., there exists a sequence $(a_{0},a_1),\ldots(a_{v - u - 1},a_{v - u})$, such that for all $0 \leq n < v - u$, $(a_n, a_{n+1}) \in E^{u + n}$, $a_0 = a$ and $a_{v - u} = i$.

    From Definition \ref{def.consensus.matinf} of the cumulative influence matrix, we have

    \begin{align*}
        \matinf{u}{v} &= \omat{A}^{v - 1}\ldots\omat{A}^{u},
    \end{align*}

    recall that by definition, the entry $(i,a)$ of the product of matrices is

    \begin{align*}
        \matinf{u}{v}_{i,a} = \sum^{N}_{k_1 = 1}\sum^{N}_{k_2 = 1}\ldots\sum^{N}_{k_{v - u - 1} = 1} \omat{A}^{v - 1}_{i,k_{v - u - 1}}\ldots \omat{A}^{u}_{k_1,a}.
    \end{align*}

    Since the sequence $(a_{0},a_1),\ldots(a_{v - u - 1},a_{v - u})$, such that for all $0 \leq n < v - u$, $(a_{n},a_{n + 1}) \in E^{u + n}$, exists, then there exists the influences $I^{u}_{a,a_1}$, \ldots $I^{v - 1}_{a_{v - u - 1},i} > 0$, moreover, each one is greater or equal than $I_{\min}$. We can choose a particular assignment of variables $k_1 = a_1,\; \ldots,\; k_{v-u-1} = a_{v-u-1}$. Then

    \begin{align*}
        \matinf{u}{v}_{i,a} &\geq I^{v - 1}_{a_{v - u - 1},i}\ldots I^{u}_{a,a_1}\\
        &\geq I_{\min}\ldots I_{\min},\\
        &= (I_{\min})^{v - u}.
    \end{align*}

    Since this inequality holds for all $i \in A$, then we have $\matinf{u}{v}_{i,a} \geq (I_{\min})^{v - u}$. By Definition \ref{def.consensus.broadcast}, $a$ is an $\epsilon$-broadcast agent for run $\pi$ on $\coint{u}{v}$, with $\epsilon = (I_{\min})^{v - u}$.
\end{proof}

\begin{lemma}\label{lemma.proofs.espboundexten}
    Let $\epsilon \in \reals_{>0}$, $\Delta \in \nats_{>0}$, $\coint{u}{v}$ be a non empty time interval, $M$ be an AGOTS and $\pi$ be a run of $M$. If $\broadag{u}{u + \Delta}{\epsilon}{\pi} \neq \emptyset$ and $u + \Delta \leq v$ then $\broadag{u}{v}{\epsilon}{\pi} \neq \emptyset$.
\end{lemma}

\begin{proof}
    This proof is a consequence of Lemma \ref{lemma.proofs.transstobou}. Note that

    \begin{align*}
        \matinf{u}{v} &= \left\{\begin{array}{lcc}
            \matinf{u + \Delta}{v}\matinf{u}{u + \Delta}, & \mbox{ if } \Delta < v - u,\\
             \matinf{u}{u + \Delta}, & \mbox{ if } \Delta = v - u.
        \end{array}
        \right.
    \end{align*}

    If $\Delta = v - u$, it is done.

    By Definition \ref{def.consensus.broadcast}, $\broadag{u}{u + \Delta}{\epsilon}{\pi} \neq \emptyset$ implies that there exists $a \in A$, such that for all $i \in A$, $\matinf{u}{u + \Delta}_{i,a} \geq \epsilon$. Since the matrices $\matinf{u + \Delta}{v}$ and $\matinf{u}{u + \Delta}$ are row stochastic (the product of stochastic matrices Lemma \ref{lemma.proofs.stochprod}) then by Lemma \ref{lemma.proofs.transstobou}, for all $i \in A$, $\matinf{u}{v}_{i,a} = (\matinf{u + \Delta}{v}\matinf{u}{u + \Delta})_{i,a} \geq \epsilon$. Finally $a \in \broadag{u}{v}{\epsilon}{\pi}$, in consequence $\broadag{u}{v}{\epsilon}{\pi} \neq \emptyset$.
\end{proof}

Now, let us prove the Theorem. By Lemma \ref{lemma.proofs.broadespbroad}, for all $n \in \nats$, $\broadag{t_n}{t_n + \Delta}{\epsilon}{\pi} \neq \emptyset$, with $\epsilon = (I_{\min})^{\Delta}$. By Lemma \ref{lemma.proofs.espboundexten}, if $\broadag{t_n}{t_n + \Delta}{\epsilon}{\pi} \neq \emptyset$, for all $n \in \nats$, then $\broadag{t_n}{t_{n + 1}}{\epsilon}{\pi} \neq \emptyset$. Finally, by Theorem \ref{thm.consensus.concepsbroad}, the run $\pi$ converges to consensus.

\subsection{Proof of Corollary \ref{cor.mk-fairness}}

Let $G=(A,E,I)\in\GraphSet$, $\sigma^{\mathsf g}$ be a gossip scheduler
over $G$, $M$ be an AGOTS, and $\pi$ be the run generated by
$(\sigma^{\mathsf g},M)$. Let $w=e_0e_1\cdots$ be the sequence of
non-self edges activated by $\sigma^{\mathsf g}$ in $\pi$.

\textbf{Hypothesis:}
\begin{itemize}
    \item[1.] $(A,E)$ is strongly connected.
    \item[2.] $I_{b,a}<1$ for every $(b,a)\in E$.
    \item[3.] $\pi$ is $(m,k)$-fair for some $k\in\nats_{>0}$, with
    $m\geq|A|-1$.
\end{itemize}

\textbf{Conclusion:} The run $\pi$ converges to consensus.

The proof proceeds by showing that $m$-bounded fairness produces a
broadcast agent within a bounded subinterval, reducing to
Theorem~\ref{thm.consensus.convbouint}.

\begin{lemma}\label{lemma.proofs.mkbroadcast}
Under these hypotheses, if the positions $\coint{s}{s+mk}$ of $w$
form a concatenation of $m$ complete $k$-windows, then every agent is a
broadcast agent on $\coint{s}{s+mk}$.
\end{lemma}

\begin{proof}
Let $a \in A$. Since $(A,E)$ is strongly
connected, for each $i\in A$ there exists a directed path from $a$
to $i$ in $(A,E)$; a shortest one has length $\ell_i\leq|A|-1\leq m$.

Fix a target agent $i$ and let $a_0=a,a_1,\ldots,a_{\ell_i}=i$ be
such a path. The edge $(a_0,a_1)$ appears in the first complete
$k$-window at some time $s_0$. The edge $(a_1,a_2)$ appears in the
second complete $k$-window at some time $s_1>s_0$. Continuing, each
edge $(a_{j},a_{j+1})$ appears in the $(j+1)$-th window at some
time $s_j$.

Between consecutive activation times $s_j$ and $s_{j+1}$, the
gossip scheduler may activate other edges. At each such
intermediate step, agent $a_{j+1}$ retains a positive self-loop:
if edge $(c,d)$ is activated with $d=a_{j+1}$, the self-influence is
$1-I_{c,d}>0$ (by hypothesis 2); if $d\neq a_{j+1}$, the
self-influence is $1$. The same holds for $a$ before $s_0$ and for $i$
after $s_{\ell_i-1}$. This yields a time-ordered path from $a$ to
$i$ over $\coint{s}{s+mk}$: self-loops $(a,a)$ at times $s,\ldots,s_0-1$,
edge $(a_0,a_1)$ at time $s_0$, self-loops $(a_1,a_1)$ at
times $s_0+1,\ldots,s_1-1$, edge $(a_1,a_2)$ at time $s_1$, and
so on, up to self-loops $(i,i)$ at times $s_{\ell_i-1}+1,\ldots,s+mk-1$
(only self-loops $(a,a)$ if $i=a$).

Since this holds for each $i\in A$, agent $a$ is a broadcast agent
on $\coint{s}{s+mk}$.
\end{proof}

\begin{lemma}\label{lemma.proofs.mkimin}
Under hypothesis 2, the minimum active edge weight in any gossip
graph produced by $\sigma^{\mathsf g}$ satisfies
$I^t_{j,i}\geq I_{\min}$ for all $t\in\nats$ and $(j,i)\in E^t$,
where $I_{\min}=\min_{(b,a)\in E,\,b\neq a}\min(I_{b,a},\,1-I_{b,a})>0$.
\end{lemma}

\begin{proof}
At each time $t$, the gossip scheduler activates a single non-self
edge $(b,a)$. The resulting gossip graph has three types of positive
weights: $I^t(b,a)=I_{b,a}$, $I^t(a,a)=1-I_{b,a}$, and
$I^t(c,c)=1$ for $c\neq a$. Since $0<I_{b,a}<1$ (by hypothesis 2
and the definition of influence graph), both $I_{b,a}$ and
$1-I_{b,a}$ are positive. Taking the minimum over all edges gives
$I_{\min}=\min_{(b,a)\in E,\,b\neq a}\min(I_{b,a},\,1-I_{b,a})>0$, and
every active weight is at least $I_{\min}$.
\end{proof}

By Definition \ref{def.mk-fairness}, every suffix of $w$ contains a concatenation
of $m$ complete $k$-windows. Let $\Delta = m\cdot k$, and choose $\timepart{T}{t}{n}$
inductively: $t_0$ is the start of such a concatenation in $w$, and $t_{n+1}$ the
start of one in the suffix of $w$ from position $t_n+\Delta$. Then $T$ is a time
partition and $t_n + \Delta \leq t_{n + 1}$ for every $n$.

By Lemma~\ref{lemma.proofs.mkbroadcast},
$\broadag{t_n}{t_n + \Delta}{}{\pi} \neq \emptyset$.
By Lemma~\ref{lemma.proofs.mkimin}, all active
edge weights are at least $I_{\min}>0$. The result follows from
Theorem~\ref{thm.consensus.convbouint}.

% By Lemma~\ref{lemma.proofs.mkbroadcast},
% every suffix of $w$ contains an interval of length at most $\Delta=m\cdot k$
% with a broadcast agent. By Lemma~\ref{lemma.proofs.mkimin}, all active
% edge weights are at least $I_{\min}>0$. The result follows from
% Theorem~\ref{thm.consensus.convbouint}.

\subsection{Proof of Corollary~\ref{cor.consensus.bias}}

Let $G$, $\beta$, $\sigma$, and $M$ be as in the corollary, and let
the run $\pi$ generated by $(\sigma,M)$ be $(m,k)$-fair with
$m\geq|A|-1$, with
$\GraphSeq(\pi)=\{G^t=(A,E^t,I^t)\}_{t\in\nats}$ and activation set
$S_t$ at time $t$.

\textbf{Weight floor.} For $(b,a)\in S_t$ and
$z=\ovec{x}^t_b-\ovec{x}^t_a$, we have
$I^t(b,a)=I_{b,a}(1+\delta_{a,b}-|z|)/(1+\delta_{a,b})\geq
I_{b,a}\,\delta_{a,b}/(1+\delta_{a,b})$, with $I^t(b,a)=I_{b,a}$ if $z=0$;
non-self edges outside $S_t$ have weight $0$. Since $I^t(b,a)\leq I_{b,a}$
for $b\neq a$, $I^t(a,a)\geq I_{a,a}>0$. Hence $(a,a)\in E^t$ for every
$a$ and $t$, and every edge of $E^t$ has weight at least
\[
I_{\min}=\min\Bigl(\min_{a\in A}I_{a,a},\ \min_{(b,a)\in E,\,b\neq a}
\frac{I_{b,a}\,\delta_{a,b}}{1+\delta_{a,b}}\Bigr)>0.
\]

\textbf{Recurrent broadcast.} Let $\Delta=mk$. By $(m,k)$-fairness,
every suffix of $S_0S_1\cdots$ contains a concatenation of $m$ complete
$k$-windows; choose such blocks $\coint{t_n}{t_n+\Delta}$ inductively, with
$t_{n+1}\geq t_n+\Delta$. Fix $n$ and $a,i\in A$, and let
$a=a_0,\ldots,a_\ell=i$ be a shortest path in $(A,E)$, so $\ell\leq|A|-1\leq m$.
For $j<\ell$, the edge $(a_j,a_{j+1})$ belongs to $S_{s_j}$ for some
$s_j$ in the $(j+1)$-th window of the block, so
$t_n\leq s_0<\cdots<s_{\ell-1}<t_n+\Delta$. As every agent has a
self-loop in every $E^t$, waiting at $a_j$ (using its self-loop) until $s_j$, crossing
$(a_j,a_{j+1})$ at $s_j$, and waiting at $i$ after $s_{\ell-1}$ gives a
time-ordered path, so $\infcomm{a}{i}{t_n}{t_n+\Delta}$. Hence
$a\in B^{\pi,\coint{t_n}{t_n+\Delta}}$, and
Theorem~\ref{thm.consensus.convbouint} yields consensus.

\textbf{Recovered result.} When $S_t$ contains every non-self edge of
$G$ for every $t$, $G\!\upharpoonright\!S_t=G$, so $\sigma$ is the bias
scheduler of Definition~\ref{def.bias-run}, and the run is
$(m,1)$-fair for every $m$: the corollary contains the synchronous
confirmation-bias case, with self-loops, of the consensus theorem
of~\cite{alvim-multiagentopinion-forte2024}, which holds for every
continuous receptive-resistant bias and needs no self-loops. The
$\delta=0$ bias of~\cite{Alvim2023}, whose consensus theorem assumes
a non-radical initial state, is not covered.

\subsection{Weak ergodicity and $\epsilon$-broadcast agents (Remark~\ref{rem:ergodic})}

\begin{lemma}\label{lemma.proofs.ergequiv}
Let $\pi$ be a run of an AGOTS with $N$ agents and matrices
$\{\omat{A}^t\}_{t\in\nats}$. The following are equivalent:
\begin{itemize}
\item[1.] for some $\epsilon>0$ and time partition
  $T=\{t_n\}_{n\in\nats}$, $\broadag{t_n}{t_{n+1}}{\epsilon}{\pi}\neq\emptyset$
  for every $n$;
\item[2.] $\{\omat{A}^t\}_{t\in\nats}$ is weakly ergodic;
\item[3.] for every $\epsilon\in(0,1/N)$ there is a time partition
  $T=\{t_n\}_{n\in\nats}$ with $t_0=0$ and
  $\broadag{t_n}{t_{n+1}}{\epsilon}{\pi}\neq\emptyset$ for every $n$.
\end{itemize}
Moreover, 1 holds if, for some time partition
$T=\{t_n\}_{n\in\nats}$ and some $\epsilon_n>0$ with
$\sum_n\epsilon_n=\infty$, $\broadag{t_n}{t_{n+1}}{\epsilon_n}{\pi}\neq\emptyset$
for every $n$.
\end{lemma}

\begin{proof}
Item 3 implies 1 trivially. For 1 implies 2, Lemma~\ref{lemma.proofs.broadscr}
gives $\{\matinf{t_n}{t_{n+1}}\}\geq\epsilon$ for every $n$, so the
subdivision $t_0<t_1<\cdots$, preceded by $0$ if $t_0>0$, has a
divergent sum of scrambling coefficients, and
Proposition~\ref{pro.prelim.ergodic} applies. With $\epsilon_n$ in place
of $\epsilon$ the sum is at least $\sum_n\epsilon_n=\infty$, which gives
2, hence 3 by the next paragraph, hence 1: this proves the last claim.

For 2 implies 3, let $\epsilon\in(0,1/N)$ and $\eta=1/N-\epsilon$. Let
$t_0=0$ and, given $t_n$, use weak ergodicity with $s=t_n$ to obtain
$v>t_n$ such that
$\bigl|\matinf{t_n}{v}_{i,k}-\matinf{t_n}{v}_{i',k}\bigr|\leq\eta$ for all
$i,i',k$. The first row of the stochastic matrix $\matinf{t_n}{v}$ has
an entry $\matinf{t_n}{v}_{1,j}\geq 1/N$, so
$\matinf{t_n}{v}_{i,j}\geq 1/N-\eta=\epsilon$ for every $i$. Expanding the
product $\omat{A}^{v-1}\cdots\omat{A}^{t_n}$, a positive entry $(i,j)$
requires agents $j=a_0,\ldots,a_{v-t_n}=i$ with
$(a_m,a_{m+1})\in E^{t_n+m}$ for every $m$, that is,
$\infcomm{j}{i}{t_n}{v}$. Hence $j\in\broadag{t_n}{v}{\epsilon}{\pi}$, and
we let $t_{n+1}=v$.
\end{proof}

\end{document}